\documentclass[11pt]{article}

\usepackage[T1]{fontenc}
\usepackage[utf8]{inputenc}
\usepackage{lmodern}
\usepackage{microtype}
\usepackage[margin=1in]{geometry}
\usepackage{csquotes}

\usepackage{amsmath,amssymb,amsfonts}
\usepackage{algorithm}
\usepackage{algpseudocode}
\usepackage{graphicx}
\usepackage{textcomp}
\usepackage{xcolor}
\usepackage{booktabs}
\usepackage{multirow}
\usepackage{array}
\usepackage{makecell}
\usepackage{tabularx}
\usepackage[most]{tcolorbox}
\usepackage{tikz}
\usetikzlibrary{positioning,arrows.meta,calc}
\usepackage[hidelinks]{hyperref}
\providecommand{\Description}[1]{}

\newtcolorbox{rqbox}{
    colback=gray!8,
    colframe=gray!40,
    boxrule=0.8pt,
    arc=4mm,
    left=5mm,
    right=5mm,
    top=4mm,
    bottom=4mm,
    before skip=8pt,
    after skip=8pt
}

\def\BibTeX{{\rm B\kern-.05em{\sc i\kern-.025em b}\kern-.08em
    T\kern-.1667em\lower.7ex\hbox{E}\kern-.125emX}}

\newcommand{\HiMAR}{HiMAR}

\begin{document}
\title{\HiMAR{}: Rethinking CVE-to-CWE Mapping as Multi-Label Hierarchical Retrieval}

\author{%
Ainaz Jamshidi\\
University of Maryland, Baltimore County\\
\texttt{ainazj1@umbc.edu}
\and
Lei Zhang\\
University of Maryland, Baltimore County\\
\texttt{leizhang@umbc.edu}
}
\date{}

\maketitle

\begin{abstract}

Accurate mapping from Common Vulnerabilities and Exposures (CVEs) to Common Weakness Enumeration (CWE) categories supports vulnerability triage, remediation, and security automation. Existing methods primarily formulate this task as fixed-label classification or direct text-similarity matching. However, these formulations inadequately address vulnerabilities with multiple valid CWE labels, evolving label inventories, and the hierarchical overlap among weakness categories. For example, conventional contrastive training can introduce false-negative supervision when a CVE is paired with one valid CWE but another CWE valid for that CVE, introduced by a different example in the same batch, is treated as a negative candidate.

In this paper, we present HiMAR, a multi-label-aware Siamese retrieval framework that maps CVE and CWE descriptions into a shared representation space. HiMAR prevents annotated valid labels from becoming in-batch negatives and refines the resulting encoder using mined negatives. We compare nearest non-exact, hierarchy-aware, and semi-hard negative-selection strategies, and evaluate predictions using both exact and hierarchy-aware ranking metrics.

Across five random seeds, HiMAR outperforms the evaluated lexical, dense-retrieval, cross-encoder, and LLM-based baselines in both a 324-class fine-grained setting and a 92-class higher-support setting. Semi-hard refinement performs best overall, achieving Recall@10 of 0.9292 and 0.9695, respectively. When evaluated on 2026 CVEs without further fine-tuning, HiMAR retains Recall@10 of 0.9020 and 0.9553. These results support multi-label-aware hierarchical retrieval as a promising foundation for analyst-facing CVE-to-CWE recommendation.

\end{abstract}

\vspace{0.75em}


\section{Introduction}
Modern vulnerability management requires understanding not only which software products are vulnerable, but also why the vulnerabilities occur. Public vulnerability databases organize disclosed vulnerabilities using Common Vulnerabilities and Exposures (CVEs)\footnote{\url{https://www.cve.org}}, while Common Weakness Enumeration (CWE)\footnote{\url{https://cwe.mitre.org}} categories describe the underlying weakness patterns that lead to those vulnerabilities~\cite{nist_nvd_cve_process,nist_nvd_cwe_slice,cwe_list_4191}. Accurate CVE-to-CWE mapping supports vulnerability triage, prioritization, remediation planning, secure development analytics, and downstream security automation~\cite{nist_nvd_cwe_slice,albanese2024cve2cwe}.

Despite its practical importance, CVE-to-CWE mapping remains difficult to automate. CVE descriptions are often short, heterogeneous, and written at varying levels of technical specificity; CWE categories are hierarchical and semantically overlapping. Thus, a vulnerability may be mapped to a general parent category, a more specific child category, or multiple related categories depending on the available evidence and analyst interpretation. Consequently, an effective mapping method must accommodate both fine-grained semantic distinctions and the ambiguity inherent in real vulnerability descriptions. 

Prior work has approached CVE-to-CWE mapping through classification-based and embedding-similarity methods~\cite{das2021v2wbert,albanese2024cve2cwe,simonetto2024text2weak}. Classification-based methods are straightforward when the label set is fixed, but they are less flexible when new CWE categories appear or when the taxonomy evolves. Pure similarity-based methods are more extensible because they can rank textual CWE definitions, but off-the-shelf embeddings are not explicitly trained to discriminate among closely related weakness types. More importantly, prior semantic-retrieval pipelines do not explicitly account for the multi-label nature of CVE annotations. A further challenge is label leakage: CVE and CWE identifiers may appear in raw text and can allow models to exploit direct label tokens rather than learning semantic relationships~\cite{mao2025towards,brust2023romeo}.

This paper introduces \textbf{Hi}erarchical \textbf{M}ulti-label-\textbf{A}ware \textbf{R}etrieval (\textbf{\HiMAR{}}), which reformulates CVE-to-CWE mapping as a leakage-aware semantic retrieval task. Given a CVE description, \HiMAR{} ranks CWE descriptions and returns the top-$k$ most relevant weaknesses. This formulation provides ranked, analyst-facing outputs, supports evaluation beyond top-1 classification, and enables efficient deployment through separate query and candidate encoding. To accommodate the multi-label nature of CVE annotations, \HiMAR{} uses a multi-label-safe batching strategy that prevents valid CWE labels from being treated as in-batch negatives under Multiple Negatives Ranking Loss (MNRL). We further investigate exact, semi-hard, and hierarchy-aware negative-mining strategies for refinement, and evaluate the resulting rankings using both exact and hierarchy-aware metrics.

Our contributions are as follows. 
\textbf{First, multi-label-safe retrieval and batching.} 
We introduce \HiMAR{}, a semantic retrieval framework that addresses false-negative supervision in contrastive CVE-to-CWE training. In multi-label vulnerability data, another example's positive CWE can also be a valid label for the current CVE anchor. \HiMAR{} therefore extends ordinary no-duplicate MNRL batching with a cross-anchor valid-label constraint that prevents annotated valid CWEs from being used as in-batch negatives. We evaluate this design through a controlled comparison of batching strategies that distinguishes standard duplicate avoidance from the proposed multi-label-aware constraint. 
\textbf{Second, negative-selection framework.} 
We further fine-tune \HiMAR{} through a triplet-loss refinement stage using negatives mined with three strategies: nearest non-exact hard negatives, semi-hard negatives, and hierarchy-aware hard negatives. We systematically compare their effects on retrieval performance, showing that the most similar non-exact candidate is not necessarily the most useful training negative. 
\textbf{Third, exact and hierarchy-aware evaluation.} 
We introduce an evaluation protocol that uses both exact and hierarchy-aware multi-label ranking metrics. The latter recognizes predictions located within one or two graph edges of any valid CWE. This allows us to distinguish exact matches from taxonomy-near predictions and more distant errors. 
\textbf{Lastly, fine-grained and temporal evaluation.} 
We evaluate \HiMAR{} against lexical, dense-retrieval, cross-encoder, and LLM-based baselines under two label-space settings: a fine-grained setting containing 324 CWE classes and a higher-support setting containing 92 classes. We further evaluate forward temporal generalization by applying models trained on 2025 CVEs to 2026 CVEs without additional fine-tuning.

\section{Background and Related Work}\label{sec:background}
\subsection{CVE-to-CWE Mapping}

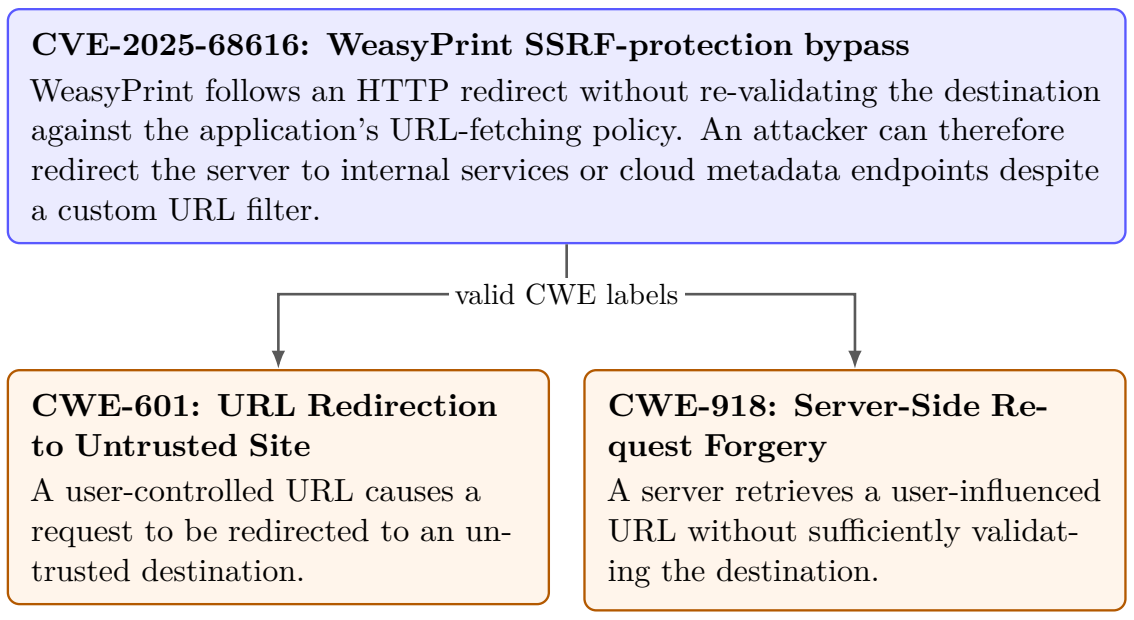
\begin{figure}[t]
\centering
\scalebox{0.55}{%
\begin{tikzpicture}[
    cvebox/.style={
        draw=blue!65,
        fill=blue!8,
        rounded corners=4pt,
        line width=0.8pt,
        text width=0.78\textwidth,
        inner sep=8pt,
        align=left
    },
    cwebox/.style={
        draw=orange!70!black,
        fill=orange!8,
        rounded corners=4pt,
        line width=0.8pt,
        text width=0.36\textwidth,
        inner sep=8pt,
        align=left
    },
    association/.style={
        -{Latex[length=2.2mm]},
        line width=0.9pt,
        draw=black!65
    }
]

\node[cvebox] (cve) {
    \textbf{CVE-2025-68616: WeasyPrint SSRF-protection bypass}\\[2pt]
    WeasyPrint follows an HTTP redirect without re-validating the
    destination against the application's URL-fetching policy. An attacker
    can therefore redirect the server to internal services or cloud metadata
    endpoints despite a custom URL filter.
};

\node[cwebox, below=15mm of cve, xshift=-0.21\textwidth] (cwe601) {
    \textbf{CWE-601: URL Redirection to Untrusted Site}\\[2pt]
    A user-controlled URL causes a request to be redirected to an
    untrusted destination.
};

\node[cwebox, below=15mm of cve, xshift=0.21\textwidth] (cwe918) {
    \textbf{CWE-918: Server-Side Request Forgery}\\[2pt]
    A server retrieves a user-influenced URL without sufficiently
    validating the destination.
};

\coordinate (branch) at ($(cve.south)+(0,-6mm)$);

\draw[line width=0.9pt, draw=black!65]
    (cve.south) -- (branch);

\draw[association]
    (branch) -| (cwe601.north);

\draw[association]
    (branch) -| (cwe918.north);

\node[
    fill=white,
    inner sep=2pt,
    font=\small
] at (branch) {valid CWE labels};

\end{tikzpicture}
}
\caption{Running example illustrating the multi-label nature of CVE-to-CWE
mapping. CVE-2025-68616~\cite{nvdCVE202568616} combines an unsafe redirect with a server-side
request-forgery mechanism and is consequently associated with both CWE-601
and CWE-918. A learning method that treats one of these labels as a negative
for the other introduces false-negative supervision.}
\Description{Diagram showing the description of CVE-2025-68616 connected
to two valid weakness labels, CWE-601 and CWE-918, illustrating that one
vulnerability can have multiple valid CWE labels.}
\label{fig:multilabel-running-example}
\end{figure}

The CVEs identify disclosed vulnerability instances, whereas the CWE catalog organizes recurring software-weakness types and their relationships~\cite{nist_nvd_cve_process,cwe_list_4191}. CWE entries form a directed acyclic graph in which a weakness may have multiple parents, and increasingly specific entries refine broader weakness families. Nearby CWEs can therefore be semantically related without being interchangeable. Because CVE descriptions are often short or underspecified, mapping a CVE to the appropriate CWE is both a semantic and a granularity-sensitive task.

A CVE may also have multiple annotated CWE labels. Figure~\ref{fig:multilabel-running-example}, for example, shows a vulnerability associated with both an unsafe-redirection weakness and server-side request forgery. Treating either annotated CWE as a negative for the other would introduce incorrect supervision. This property makes single-label formulations, and contrastive objectives that assume one valid candidate per query, an imperfect representation of the available supervision.

Early automated approaches treated CVE-to-CWE mapping as supervised text classification and evaluated conventional machine-learning or neural models over restricted sets of frequent CWE classes~\cite{na2016study,aota2020automation}. For example, Na et al. evaluated only the 3, 5, and 10 most frequent classes, leaving limited evidence for the long tail of CWE labels~\cite{na2016study}. Later work incorporated taxonomy structure. ThreatZoom uses a hierarchical neural architecture to narrow predictions along the CWE hierarchy~\cite{aghaei2019threatzoom}, while V2W-BERT combines language modeling, link-prediction ideas, and transfer learning for hierarchical multiclass prediction, including rare or unseen weaknesses~\cite{das2021v2wbert}. Kota et al. train semantic cross-encoders at different levels of CWE View-1003 and connect them in a coarse-to-fine pipeline~\cite{kota2024cwe}. More recently, Simonetto et al. combine fine-tuned language models with CWE hierarchy information~\cite{simonetto2026knowing}. These approaches demonstrate the value of taxonomy structure, but most retain a classification-oriented formulation.

A complementary line of work treats mapping as ranking or semantic retrieval. Haddad et al. formulate the task as human-in-the-loop ranking and compare BM25, Sentence-BERT, and rankT5~\cite{haddad2023automated}. CVE2CWE constructs TF--IDF representations from vulnerability descriptions associated with each weakness and ranks candidates by cosine similarity~\cite{albanese2024cve2cwe}. Text2Weak embeds CVE and CWE descriptions and performs nearest-neighbor matching without task-specific representation learning~\cite{simonetto2024text2weak}. Retrieval-augmented LLM approaches have also been studied for zero-shot vulnerability classification~\cite{nordqvist2026rag}. Ranking is attractive for analyst-facing use and can accommodate a changing candidate inventory, but prior retrieval pipelines do not explicitly prevent one annotated label of a multi-label CVE from becoming a negative for another.

\subsection{Dense Retrieval and Contrastive Learning}
Dense bi-encoders independently map queries and candidates into a shared vector space, enabling candidate embeddings to be precomputed and searched efficiently~\cite{karpukhin2020dpr,Reimers2019SentenceBERT}. Cross-encoders instead jointly encode each query--candidate pair and can model fine-grained token interactions at greater inference cost~\cite{nogueira2019passage}. This distinction motivates our use of a bi-encoder for full-catalog retrieval and cross-encoders as reranking baselines.

The MNRL trains a bi-encoder from positive query--candidate pairs by treating the other candidates in the same mini-batch as negatives~\cite{henderson2017efficient,Reimers2019SentenceBERT}. This reuse provides an efficient retrieval objective, but it assumes that every off-diagonal candidate is irrelevant to the corresponding anchor. That assumption need not hold for CVE-to-CWE mapping: when a CVE has multiple valid CWE labels, a CWE introduced as another example's positive candidate may also be valid for the current CVE. Standard MNRL can consequently push apart a CVE and one of its annotated weaknesses. This task-specific failure mode motivates HiMAR's multi-label-safe batch construction; Section~\ref{sec:multilabel-safe-sampling} defines the objective and constraints formally.

Contrastive-learning research shows more generally that sampled negatives may share the anchor's latent class~\cite{chuang2020debiased}; in dense retrieval, incomplete relevance judgments can likewise cause relevant items to be treated as negatives~\cite{wang2024false}. Hard-negative mining can strengthen retrieval training~\cite{zhan2021optimizing}, but candidates nearest to a query are also those most likely to be relevant yet unannotated or semantically ambiguous. Multi-label supervised contrastive learning addresses a related problem by weighting sample relationships according to label-set overlap~\cite{zhang2024multilabel}. HiMAR targets the concrete CVE-to-CWE case: its batch construction excludes every annotated valid label from the in-batch negative set, while its refinement stage compares exact, hierarchy-aware, and semi-hard negative selection~\cite{schroff2015facenet}. Thus, our contribution is not the identification of false negatives in contrastive learning generally, but their explicit treatment in multi-label, hierarchy-structured CVE-to-CWE retrieval.

\section{The \HiMAR{} Framework}\label{sec:framework}

\subsection{Problem Formulation}

Let
$\mathcal{D}=\{(x_i,Y_i)\}_{i=1}^{N}$
denote a collection of CVEs, where $x_i$ is the cleaned
description of CVE $i$ and $Y_i\subseteq\mathcal{C}$ is its
nonempty set of annotated CWE labels. Because a CVE may be
associated with multiple CWEs, the target is a set of valid
labels rather than a single class. From the training partition,
we construct the candidate inventory
\begin{equation}
\mathcal{C}_{\mathrm{train}}
=
\bigcup_{(x_i,Y_i)\in\mathcal{D}_{\mathrm{train}}} Y_i.
\label{eq:candidate-inventory}
\end{equation}
Each candidate $c\in\mathcal{C}_{\mathrm{train}}$ is represented
by a textual description $t_c$ derived only from the
training data.

Given a CVE description $x_i$, \HiMAR{} learns a scoring function $s_\theta(x_i,c)$, computed using $x_i$ and the description $t_c$ of candidate $c$. It ranks all candidates in
$\mathcal{C}_{\mathrm{train}}$ in descending order of relevance.
Let $\pi_\theta(x_i)$ denote the resulting ranking. For an
evaluable CVE, the rank of its highest-ranked valid candidate is
\begin{equation}
r_i^{*}
=
\min_{c\in Y_i\cap\mathcal{C}_{\mathrm{train}}}
\operatorname{rank}_{\pi_\theta(x_i)}(c).
\label{eq:best-valid-rank}
\end{equation}
The retrieval objective is to place at least one valid CWE near
the top of the ranking, thereby minimizing $r_i^{*}$. At
inference time, the model returns the first $k$ candidates in
$\pi_\theta(x_i)$. Although evaluation is based on the
highest-ranked valid CWE, the complete label set $Y_i$ is
retained during training to ensure that no annotated valid
label is incorrectly treated as a negative.

\begin{figure}
    \centering
    \includegraphics[width=0.7\linewidth]{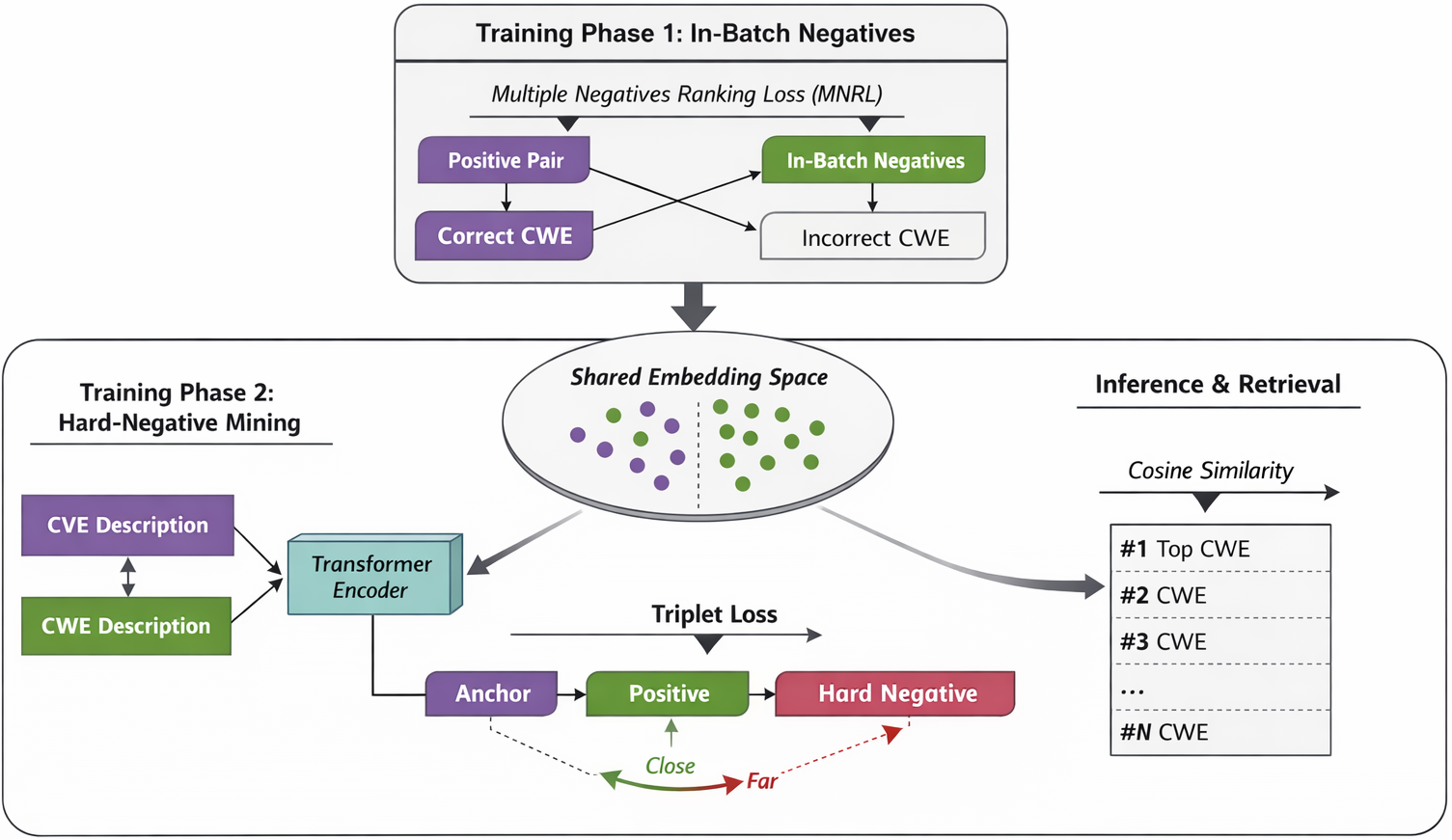}
    \caption{Two-stage siamese retrieval framework for automated CVE–CWE mapping with in-batch negatives and hard-negative refinement, followed by cosine-similarity-based top-$k$ retrieval.}
    \Description{NA}
    \label{fig:method}
\end{figure}

We additionally represent the CWE taxonomy as a graph
constructed from its \texttt{ChildOf} relationships. This graph
supports hierarchy-aware negative selection and evaluation. A predicted CWE is counted as an exact match only if it belongs to the valid label set $Y_i$. Predictions that are close to a valid CWE in the hierarchy receive credit only under the hierarchy-aware metrics. Figure~\ref{fig:method} summarizes the overall two-stage HiMAR framework, including multi-label-safe contrastive training, negative refinement, and top-\(k\) retrieval.

\subsection{Input and Candidate Construction}
\label{sec:Input_construct}

We remove explicit CVE and CWE identifiers, and URLs from CVE
descriptions so that the model relies on vulnerability semantics rather
than direct label mentions.

Because the same CWE label may appear with multiple textual variants, we construct a canonical representative text for each CWE using only the training split. Specifically, for each CWE label, we select the longest cleaned description observed in the corresponding training partition and use it as the fixed canonical representation for that CWE.
Dataset sources, filtering criteria, class-frequency settings, and split construction are described in Section~\ref{sec:dataset-and-splits}.


\subsection{Siamese Bi-Encoder}

We adopt a siamese bi-encoder architecture to learn a shared semantic embedding space for vulnerability descriptions and weakness definitions. Specifically, both CVE and CWE texts are encoded using the same pretrained transformer encoder $f_{\theta}(\cdot)$, as shown in Eq.~\ref{eq1}, ensuring that the two modalities are mapped into a common vector space. Given a CVE description $x_i$ and the canonical description
$t_c$ of candidate CWE $c$, the shared encoder produces:
\begin{equation}\label{eq1}
\mathbf{e}_i=f_\theta(x_i),
\qquad
\mathbf{e}_c=f_\theta(t_c).
\end{equation}
We instantiate $f_{\theta}$ using a pretrained sentence-transformer model (\texttt{all-mpnet-base-v2})~\cite{Reimers2019SentenceBERT}, which has demonstrated strong performance on semantic textual similarity and dense retrieval tasks. 
At inference time, candidates are ranked by cosine similarity:
\begin{equation}
s_\theta(x_i,c)
=
\cos\!\left(\mathbf{e}_i,\mathbf{e}_c\right).
\label{eq:cosine-score}
\end{equation}

\begin{algorithm}[t]
\caption{Construction of a multi-label-safe MNRL epoch}
\label{alg:multilabel-safe-sampler}
\tiny
\begin{algorithmic}[1]
\Require Training associations
$\mathcal{T}=\{(x_\ell,c_\ell)\}_{\ell=1}^{M}$;
valid-label mapping $\mathcal{Y}$;
target batch size $B$;
epoch seed $s_e=s+e$
\Ensure Safe batch plan $\mathcal{P}_e$

\State $B_{\mathrm{eff}} \gets
\min\!\left(
B,
\left|\{c_\ell:(x_\ell,c_\ell)\in\mathcal{T}\}\right|
\right)$
\State $\mathcal{R}\gets$ randomly permuted indices of
$\mathcal{T}$ using $s_e$
\State $\mathcal{P}_e\gets[\,]$

\While{$\mathcal{R}\neq\emptyset$}
    \State $\mathcal{B}\gets[\,]$
    \Comment{Current batch}
    \State $\mathcal{A}\gets\emptyset$
    \Comment{Selected CVE anchors}
    \State $\mathcal{L}\gets\emptyset$
    \Comment{Selected positive labels}
    \State $\mathcal{R}_{\mathrm{next}}\gets[\,]$

    \ForAll{$\ell\in\mathcal{R}$}
        \State $(x_\ell,c_\ell)\gets\mathcal{T}_\ell$

        \If{$|\mathcal{B}|<B_{\mathrm{eff}}$
        $\land\ x_\ell\notin\mathcal{A}$
        $\land\ c_\ell\notin\mathcal{L}$
        $\land\ \mathcal{Y}(x_\ell)\cap\mathcal{L}=\emptyset$
        $\land\ \forall x\in\mathcal{A},\
        c_\ell\notin\mathcal{Y}(x)$}

            \State Append $\ell$ to $\mathcal{B}$
            \State $\mathcal{A}\gets\mathcal{A}\cup\{x_\ell\}$
            \State $\mathcal{L}\gets\mathcal{L}\cup\{c_\ell\}$
        \Else
            \State Append $\ell$ to $\mathcal{R}_{\mathrm{next}}$
        \EndIf
    \EndFor

    \If{$|\mathcal{B}|\geq2$}
        \State Append $\mathcal{B}$ to $\mathcal{P}_e$
        \Comment{Retain a partial safe batch}
    \Else
        \State Discard $\mathcal{B}$
        \Comment{Singletons cannot support MNRL}
    \EndIf

    \If{$|\mathcal{R}_{\mathrm{next}}|=|\mathcal{R}|$}
        \State \textbf{raise error}
        \Comment{Defensive no-progress check}
    \EndIf

    \State $\mathcal{R}\gets\mathcal{R}_{\mathrm{next}}$
\EndWhile

\State \Return $\mathcal{P}_e$
\end{algorithmic}
\end{algorithm}


\subsection{Multi-Label-Safe In-Batch Sampling}
\label{sec:multilabel-safe-sampling}
MNRL constructs a similarity matrix from a mini-batch of
positive CVE--CWE associations and treats all off-diagonal
candidates as negatives. This assumption is problematic for
multi-label vulnerabilities. From $\mathcal{D}_{\mathrm{train}}$,
we form the indexed association collection
$\mathcal{T}=\{(x_\ell,c_\ell)\}_{\ell=1}^{M}$, where
$c_\ell\in\mathcal{Y}(x_\ell)$ and $\mathcal{Y}(x_\ell)$
denotes the complete set of annotated CWE labels for
$x_\ell$. Another association $(x_m,c_m)$ creates a false
negative for anchor $x_\ell$ whenever
$c_m\in\mathcal{Y}(x_\ell)$.


Let $\mathcal{Y}(q)$ denote the complete set of annotated CWE labels
associated with CVE $q$ in the training partition. 
We construct each mini-batch $\mathcal{B}$ such that, for every
two distinct associations
$(x_\ell,c_\ell),(x_m,c_m)\in\mathcal{B}$,
\begin{equation}
\begin{aligned}
x_\ell &\neq x_m, &
c_\ell &\neq c_m,\\
c_m &\notin \mathcal{Y}(x_\ell), &
c_\ell &\notin \mathcal{Y}(x_m).
\end{aligned}
\label{eq:safe-batch-condition}
\end{equation}

Thus, for every anchor in the batch, no off-diagonal positive
CWE is among its annotated valid labels. Consequently, every
off-diagonal candidate used by MNRL is a valid negative with
respect to the available annotations.

Algorithm~\ref{alg:multilabel-safe-sampler} presents the batch-construction
procedure. At the beginning of each epoch, the training-pair indices are
shuffled using an epoch-specific deterministic seed. The sampler then scans
the remaining pairs greedily. A pair is admitted only if its CVE anchor and
selected CWE label are not already present in the batch, none of the
previously selected CWE labels is valid for the new anchor, and the new
label is not valid for any previously selected anchor. Pairs that cannot
safely enter the current batch are deferred and reconsidered during the
construction of subsequent batches.

The target batch size is 32. If the training partition contains fewer than
32 distinct CWE labels, the target size is reduced to the number of
available labels. When a full batch cannot be formed, the sampler retains
the partial batch provided that it contains at least two safe pairs.
A remaining singleton is omitted from that epoch; critically, an unsafe
pair is never inserted to fill the batch.

We precompute one batch plan for each of the three training epochs using the seed $s_e=s+e$, where $s$ is the experiment seed and $e$ is the epoch index. Greedy construction can produce slightly different numbers of batches across epochs. Because the SentenceTransformers training interface requires a fixed number of steps per epoch, each plan is truncated to the smallest batch count observed across the three plans. Runtime assertions subsequently verify that every generated batch satisfies Eq.~\ref{eq:safe-batch-condition}. The sampler changes batch composition and retained training exposure while leaving the MNRL objective unchanged. 

\begin{figure}
    \centering
    \includegraphics[width=0.7\linewidth]{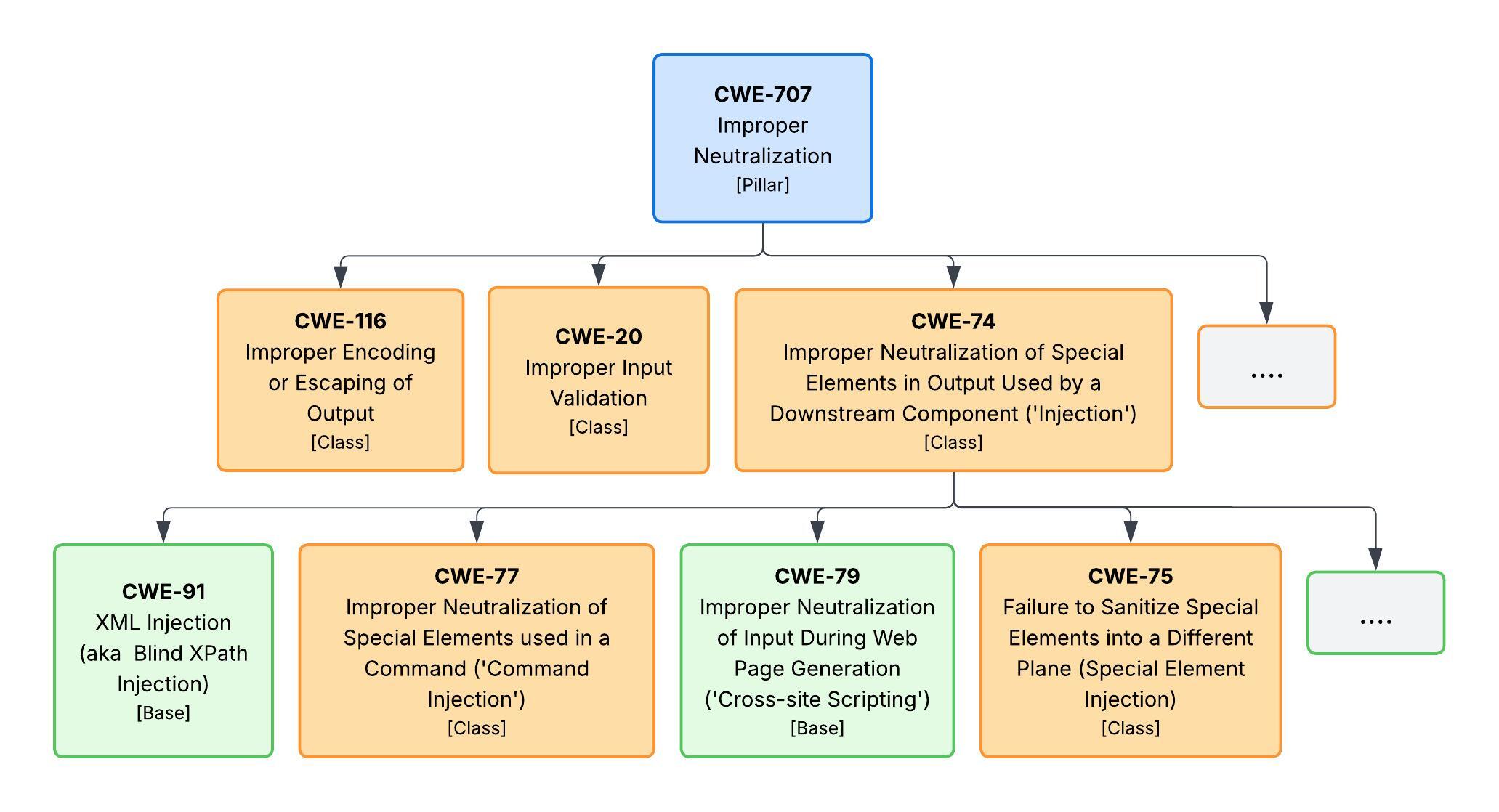}
    \caption{Example fragment of the CWE hierarchy illustrating semantic proximity among weakness classes. CWE-707 is a high-level pillar, with more specific class-level and base-level weaknesses below it, such as CWE-74 and CWE-79. This hierarchy motivates our hierarchy-aware evaluation and negative-selection strategies, where predictions near the ground-truth CWE may represent semantically meaningful near-misses rather than errors that are more distant or disconnected in the selected CWE graph.}
    \Description{NA}
    \label{fig:CWE_h}
\end{figure}

\subsection{Hard-Negative and Semi-Hard Negative Refinement}
After Phase 1, we optionally refine the bi-encoder with triplet loss. We encode all training CVEs and train-built canonical CWE candidates. We utilize cosine similarity to compute the similarity between embeddings~\cite{singhal2001modern}. We construct triplets $(x, t^+, t^-)$, where $t^+$ is a canonical text for a true CWE and $t^-$ is a high-scoring non-true CWE. We optimize a cosine-distance triplet loss:
\begin{equation}
\mathcal{L}_{\text{triplet}} = \max\left(0, d(x,t^+) - d(x,t^-) + m\right),
\label{eq:triplet}
\end{equation}
where $d$ is cosine distance and $m$ is the margin.

We evaluate three negative-selection strategies:
\begin{itemize}
    \item \textbf{Exact hard negatives:} select the top-ranked candidates that are not known true CWE labels for the CVE.
    \item \textbf{Hierarchy-aware hard negatives:} exclude any candidate CWE whose graph distance to any ground-truth CWE is at most a chosen radius. In our experiments, radius two excludes exact matches, parents/children, grandparents/grandchildren, and siblings in the undirected CWE parent-child graph.
    \item \textbf{Semi-hard negatives:} select negatives from a ranked window, such as ranks 5--30, after removing known true labels. This avoids overly close candidates that may be semantically ambiguous or incompletely annotated.\footnote{We use the term semi-hard to denote this rank-window selection strategy, rather than the classical margin-based semi-hard triplet condition.}
\end{itemize}

\subsection{Hierarchy-Aware Evaluation}

\label{sec:hierarchy-aware-evaluation}

Exact matching does not distinguish taxonomy-near predictions from more distant errors. We therefore complement exact recall with hierarchy-aware recall based on shortest-path distance in the undirected CWE \texttt{ChildOf} graph $\mathcal{G}$. Radius zero ($\rho=0$) corresponds to exact matching; radii one and two ($\rho=1 \mathrm{or} 2$) additionally recognize predictions within one and two edges of a valid label. Nearby CWEs are not assumed to be interchangeable. Section~\ref{sec:evaluation-metrics} formalizes the metric, and Figure~\ref{fig:CWE_h} illustrates these relationships.

\section{Experimental Setup}\label{sec:experiment}
\subsection{Research Questions}
\label{subsec:research-questions}

We organize the empirical evaluation around the following research
questions (RQs):

\noindent\textbf{RQ1 (Overall effectiveness):}
How effectively does \HiMAR{} retrieve valid CWE labels compared with MNRL batching variants and external retrieval/reranking baselines?

\noindent\textbf{RQ2 (Negative selection):}
How do exact hard-negative, hierarchy-aware hard-negative, and
semi-hard-negative selection strategies affect CVE-to-CWE retrieval
performance?

\noindent\textbf{RQ3 (Hierarchy-aware performance):}
To what extent are non-exact predictions located near valid CWE
labels in the CWE hierarchy?

\noindent\textbf{RQ4 (Forward temporal generalization):}
How well does the selected \HiMAR{} configuration, trained on
2025 CVEs, generalize to 2026 CVEs without additional fine-tuning?

\subsection{Dataset and Splits}
\label{sec:dataset-and-splits}
We obtain CVE descriptions and their associated CWE assignments from the official CVE List V5 repository maintained by the CVE Program~\cite{cveListV5}. CWE definitions and hierarchical relationships are obtained from the MITRE Common Weakness Enumeration repository~\cite{mitreCWE}. The primary experiments are conducted on the 2025 CVE-CWE corpus, while RQ4 uses a separate 2026 temporal evaluation set. After removing records with missing CVE descriptions, CWE identifiers, or CWE descriptions and eliminating duplicate CVE-CWE associations, the resulting corpus contains 38,360 unique CVEs, 45,266 CVE-CWE associations, and 555 distinct CWE labels. Of these CVEs, 31,720 (82.69\%) have a single CWE label, whereas 6,640 (17.31\%) are associated with multiple CWEs, confirming the multi-label nature of the task.

We construct two evaluation settings by retaining CWE labels associated with at least 5 or 50 CVEs. The frequency-$5$ setting contains 37,985 unique CVEs, 44,798 CVE-CWE associations, and 324 CWE classes, yielding a fine-grained retrieval task with a larger candidate inventory and substantially more low-support classes. Within this setting, 31,415 CVEs (82.70\%) are single-label and 6,570 (17.30\%) are multi-label. The frequency-$50$ setting contains 34,952 unique CVEs, 41,196 CVE-CWE associations, and 92 CWE classes, providing a higher-support setting with fewer rare labels. It includes 28,837 single-label CVEs (82.50\%) and 6,115 multi-label CVEs (17.50\%). 
We refer to these configurations as the \emph{324-class fine-grained setting} (frequency-$5$) and the \emph{92-class higher-support setting} (frequency-$50$). 
We used five random seeds (i.e., 42, 123, 2024, 2025, and 3407) to construct an 80/20 group-aware split using the cleaned CVE description as the grouping variable, ensuring that identical CVE descriptions do not occur in both the training and evaluation partitions. 

For RQ4, we evaluate the models trained on the 2025 data on a separate set of \texttt{CVE-2026} records. 
The 2025 and 2026 records are obtained from the same repository snapshot. We interpret this experiment as an identifier-year temporal cohort evaluation rather than a full historical deployment simulation, since it does not reconstruct the exact publication-time availability of records, annotations, or CWE taxonomy versions.
After applying the same text cleaning and deduplication procedure used for temporal evaluation, the 2026 set contains 22{,}067 unique CVEs, 27{,}196 CVE-CWE associations, and 506 distinct CWE labels. Of these CVEs, 17{,}473 (79.18\%) have a single CWE label, while 4{,}594 (20.82\%) have multiple labels.

The five seed-specific semi-hard \HiMAR{} models selected using only the within-2025 experiments are evaluated directly on this temporal set without additional training or fine-tuning. No class-frequency
filtering is applied to the 2026 data; the frequency-5 and frequency-50 settings refer to the corresponding 2025 training partitions and their
train-built candidate inventories. CVEs for which none of the valid 2026 labels appears in the relevant candidate inventory are excluded from the closed-world metrics and counted separately.

\subsection{Training Details}

We independently initialize the bi-encoder from \texttt{all-mpnet-base-v2}, for each random seed. 
The initial training phase uses MNRL with the multi-label-safe batch sampler described in Section~\ref{sec:multilabel-safe-sampling}. We train for three epochs with a target batch size of 32 and a learning rate of $2\times10^{-5}$. The number of warm-up steps is set to the larger of 100 and 10\% of the number of MNRL batches in one epoch.

For configurations that include negative-based refinement, negatives are mined using the model obtained after the MNRL training phase (see Fig.~\ref{fig:method}). All annotated valid CWEs for
the corresponding CVE are excluded from the negative candidates. We then fine-tune the model for one additional epoch using triplet loss with cosine distance, a margin of $0.01$,\footnote{We selected the triplet-loss margin from preliminary experiments over candidate values and fixed it to 0.01 for all refinement configurations reported in Table~\ref{tab:himar-results}.} a batch size of 32, and a learning rate of $4\times10^{-6}$. The number of refinement warm-up steps is set to the larger of 50 and 10\% of the number of triplet batches. 
For semi-hard refinement, we sample one negative per anchor-positive association from the specified rank window after removing all known true CWEs. Therefore, semi-hard configurations are budget-comparable to top-1 hard-negative variants, while exact top-$k$ variants with $k>1$ should be interpreted as complete strategy configurations rather than as comparisons under a strictly matched update budget.

\textbf{Sampler exposure audit.} Because the multi-label-safe sampler constrains batch composition, we audit its effective training exposure. Across five seeds, the sampler retained 95.91\% of available training associations per epoch in the frequency-5 setting and 95.61\% in the frequency-50 setting. The unused associations were due to singleton safe batches at the end of epoch construction; no additional examples were removed by fixed-length epoch truncation. The unweighted mean realized batch sizes were 7.09 and 6.49, while the example-weighted mean numbers of effective in-batch negatives per anchor were 21.58 and 19.70, respectively. Label coverage remained high: on average, 99.88\% and 99.59\% of train-observed CWE labels appeared in each retained epoch plan for the frequency-5 and frequency-50 settings. Multi-label associations were retained at slightly higher rates than single-label associations in both settings.

\textbf{Comparison of batching strategies.}
To isolate the effect of the proposed batch construction, we evaluate three MNRL variants before negative refinement. 
\emph{Conventional MNRL} uses standard shuffled mini-batches and therefore may contain duplicate anchors, duplicate positive labels, or positive labels that are valid for another anchor in the same batch. 
\emph{No-duplicate MNRL} prevents duplicate CVE anchors and duplicate selected positive CWE labels within a batch, matching the standard duplicate-avoidance practice for in-batch-negative training, but it does not check whether a selected positive label is valid for another anchor. 
\emph{Multi-label-safe MNRL} further enforces the cross-anchor valid-label constraint in Eq.~\ref{eq:safe-batch-condition}, ensuring that no off-diagonal positive CWE is among the annotated valid labels of another anchor in the batch. 
This comparison distinguishes the effect of ordinary duplicate avoidance from that of the proposed multi-label-aware constraint.

\subsection{Baselines}

All baselines share \HiMAR{}'s preprocessing, class-frequency settings, group-aware splits, train-built candidate inventories, and multi-label evaluation protocol (Sections~\ref{sec:Input_construct} and \ref{sec:dataset-and-splits}). Unless otherwise stated, neural encoders use an inference batch size of 64. The baseline configurations are as follows.


\textbf{BM25.}
We use BM25~\cite{robertson2009probabilistic} as a lexical retrieval baseline. CVE queries and canonical CWE descriptions are lowercased and tokenized into alphanumeric terms. For each outer split, $k_1 \in \{0.6,0.9,1.2,1.5,1.8,2.0\}$ and $b \in \{0,0.25,0.5,0.75,1.0\}$ are tuned on a group-aware validation partition containing 15\% of the outer training data. We select the configuration with the highest MRR, breaking ties by Recall@5 and then Recall@1. The index is subsequently rebuilt using the complete outer training partition, and each test CVE is ranked against the full train-built candidate set.


\textbf{BM25 + CrossEncoder Reranking.}
We rescore the top 20 BM25 candidates using the zero-shot \texttt{ms-marco-MiniLM-L-6-v2} CrossEncoder~\cite{wang2020minilm}. The reranked candidates are followed by all remaining candidates in their original BM25 order, yielding a complete ranking. The CrossEncoder is not fine-tuned on the CVE--CWE corpus.



\textbf{CVE2CWE-style TF-IDF Retrieval.}
Following CVE2CWE~\cite{albanese2024cve2cwe}, we construct each CWE profile by concatenating the training CVE descriptions assigned to that label. A TF-IDF vectorizer is fitted to these train-derived profiles, and test CVEs are represented in the same space. Candidates are ranked by cosine similarity between the CVE vector and each CWE profile, without using test text to construct candidate representations. This baseline evaluates whether lexical overlap between vulnerability descriptions and training-derived weakness profiles is sufficient for CVE-to-CWE retrieval, without supervised classification, dense representation learning, or task-specific neural fine-tuning.


\textbf{Frozen Pretrained Encoders.}
We evaluate \texttt{all-mpnet-base-v2}~\cite{song2020mpnet,allMpnetModel} and \texttt{all-MiniLM-L6-v2}~\cite{wang2020minilm,allMiniLMModel} as off-the-shelf dense retrievers. Each frozen SentenceTransformer independently encodes cleaned CVE descriptions and train-built canonical CWE descriptions. The embeddings are $\ell_2$-normalized, and candidates are ranked by cosine similarity. This baseline isolates generic pretrained representations from the task-specific contrastive training used by \HiMAR{}.

\textbf{Dense + CrossEncoder Reranking.}
For each frozen dense retriever, we rescore its top 20 candidates using the frozen \texttt{ms-marco-MiniLM-L-6-v2} CrossEncoder. The reranked candidates are followed by the remaining candidates in their original dense-retrieval order. Neither component is fine-tuned on the CVE--CWE corpus.


\textbf{OpenAI Embedding Encoder.}
We adapt Text2Weak~\cite{simonetto2024text2weak}, replacing its original encoder---\texttt{text-embedding-ada-002}---with \texttt{text-embedding-3-large}~\cite{openaiTextEmbedding3Large}. Without task-specific adaptation, the model encodes cleaned CVE descriptions and canonical CWE descriptions into a shared space; the $\ell_2$-normalized vectors are ranked by cosine similarity. Embeddings are cached by cleaned text across splits, while each split retains its independently constructed candidate inventory and canonical descriptions.


\textbf{Dense Retriever + LLM Reranker.}
We evaluate \texttt{GPT-5-mini}~\cite{openaiGPT5Mini} as a zero-shot reranker over the top 20 candidates retrieved by frozen \texttt{all-mpnet-base-v2}. For each candidate, the prompt provides its CWE identifier, canonical description, and initial rank, but not its cosine-similarity score. The model is instructed to rank only the supplied candidates, prioritize the most specific CWE capturing the vulnerability mechanism, and return strict JSON. We use low reasoning effort and a maximum completion budget of 3,000 tokens, without fine-tuning or in-context demonstrations.

Invalid and duplicate identifiers are removed during post-processing, and omitted candidates are appended in their original retriever order. 
Because the LLM reranker only reorders the retrieved top-20 candidates, we report CandidateRecall@20 as its upper bound. MRR@20 and MR@20 are truncated to this top-20 set, with missing valid labels assigned zero reciprocal rank and rank 21, respectively.

At the time of experimentation, \texttt{GPT-5-mini} cost \$0.25 per million input tokens and \$2.00 per million output tokens.\footnote{\url{https://developers.openai.com/api/docs/models/gpt-5-mini}} Across five seeds, the frequency-$5$ and frequency-$50$ settings required 37,985 and 34,955 requests, respectively. Assuming 2,500 input tokens and 400 billed completion tokens per request, their estimated reranking costs were \$54.13 and \$49.81. Actual costs depend on token usage; the 3,000-token completion budget is an upper bound.

\begin{table}[t]
\centering
\caption{Performance of the baseline methods under the fine-grained and higher-support class-frequency settings. Results are reported as mean $\pm$ standard deviation over five random seeds. MR denotes Mean Rank. For GPT-5-mini@20, MRR and MR are computed over the reranked top-20 candidate set and are therefore truncated relative to full-catalog ranking metrics.}
\label{tab:baseline-results}
\resizebox{\textwidth}{!}{%
\begin{tabular}{lcccccc}
\toprule
\textbf{Method/Model} &
\textbf{Class Frequency} &
\textbf{R@1} &
\textbf{R@5} &
\textbf{R@10} &
\textbf{MRR} &
\textbf{MR} \\
\midrule

BM25
& 5
& $0.1719 \pm 0.0049$
& $0.3881 \pm 0.0080$
& $0.4525 \pm 0.0060$
& $0.2684 \pm 0.0059$
& $52.9155 \pm 1.1448$ \\

BM25
& 50
& $0.2426 \pm 0.0051$
& $0.5293 \pm 0.0095$
& $0.6420 \pm 0.0075$
& $0.3852 \pm 0.0058$
& $15.4562 \pm 0.2896$ \\

\midrule

BM25 + CrossEncoder@20
& 5
& $0.1319 \pm 0.0062$
& $0.3525 \pm 0.0112$
& $0.4321 \pm 0.0154$
& $0.2481 \pm 0.0071$
& $53.8223 \pm 1.1867$ \\

BM25 + CrossEncoder@20
& 50
& $0.2158 \pm 0.0080$
& $0.5212 \pm 0.0087$
& $0.6336 \pm 0.0083$
& $0.3643 \pm 0.0074$
& $15.6398 \pm 0.3090$ \\

\midrule
CVE2CWE (TF-IDF + Cosine)
& 5
& $0.2621 \pm 0.0049$
& $\textbf{0.6299} \pm \textbf{0.0243}$
& $\textbf{0.7983} \pm \textbf{0.0055}$
& $0.4186 \pm 0.0062$
& $10.5331 \pm 0.2428$ \\

CVE2CWE (TF-IDF + Cosine)
& 50
& $0.4709 \pm 0.0075$
& $\textbf{0.8649} \pm \textbf{0.0034}$
& $\textbf{0.9326} \pm \textbf{0.0037}$
& $0.6401 \pm 0.0041$
& $3.6344 \pm 0.0998$ \\

\midrule

Frozen \texttt{all-mpnet-base-v2}
& 5
& $0.1137 \pm 0.0033$
& $0.2567 \pm 0.0054$
& $0.4267 \pm 0.0065$
& $0.2038 \pm 0.0030$
& $41.2790 \pm 0.8114$ \\

Frozen \texttt{all-mpnet-base-v2}
& 50
& $0.1917 \pm 0.0048$
& $0.5527 \pm 0.0074$
& $0.6864 \pm 0.0058$
& $0.3604 \pm 0.0050$
& $11.7521 \pm 0.2228$ \\

\midrule

Frozen \texttt{all-mpnet-base-v2} + CrossEncoder@20
& 5
& $0.1179 \pm 0.0032$
& $0.3631 \pm 0.0065$
& $0.4360 \pm 0.0060$
& $0.2320 \pm 0.0041$
& $40.8947 \pm 0.8302$ \\

Frozen \texttt{all-mpnet-base-v2} + CrossEncoder@20
& 50
& $0.2179 \pm 0.0088$
& $0.5273 \pm 0.0075$
& $0.6292 \pm 0.0078$
& $0.3717 \pm 0.0078$
& $12.3866 \pm 0.2392$ \\

\midrule

Frozen \texttt{all-MiniLM-L6-v2}
& 5
& $0.1153 \pm 0.0029$
& $0.3026 \pm 0.0034$
& $0.3904 \pm 0.0042$
& $0.2144 \pm 0.0030$
& $48.8243 \pm 0.5044$ \\

Frozen \texttt{all-MiniLM-L6-v2}
& 50
& $0.2505 \pm 0.0066$
& $0.5002 \pm 0.0060$
& $0.6391 \pm 0.0045$
& $0.3765 \pm 0.0057$
& $13.4013 \pm 0.2532$ \\

\midrule

Frozen \texttt{all-MiniLM-L6-v2} + CrossEncoder@20
& 5
& $0.1219 \pm 0.0033$
& $0.3491 \pm 0.0057$
& $0.4203 \pm 0.0058$
& $0.2268 \pm 0.0040$
& $48.4071 \pm 0.5473$ \\

Frozen \texttt{all-MiniLM-L6-v2} + CrossEncoder@20
& 50
& $0.2198 \pm 0.0083$
& $0.5144 \pm 0.0060$
& $0.6147 \pm 0.0067$
& $0.3666 \pm 0.0068$
& $13.6968 \pm 0.2811$ \\

\midrule

Text2Weak (OpenAI \texttt{text-embedding-3-large})
& 5
& $0.2602 \pm 0.0043$
& $0.4736 \pm 0.0058$
& $0.5703 \pm 0.0081$
& $0.3626 \pm 0.0048$
& $39.3010 \pm 1.3042$ \\

Text2Weak (OpenAI \texttt{text-embedding-3-large})
& 50
& $0.3773 \pm 0.0033$
& $0.6277 \pm 0.0041$
& $0.7081 \pm 0.0052$
& $0.4921 \pm 0.0036$
& $12.0432 \pm 0.2228$ \\

\midrule

Frozen \texttt{all-mpnet-base-v2} + GPT-5-mini@20
& 5
& $\textbf{0.4972} \pm \textbf{0.0036}$ & $0.5633 \pm 0.0054$ & $0.5735 \pm 0.0058$ & $\textbf{0.5266} \pm \textbf{0.0043}$ & $\textbf{9.6715} \pm \textbf{0.1031}$ \\

Frozen \texttt{all-mpnet-base-v2} + GPT-5-mini@20
& 50
& $ \textbf{0.6604} \pm \textbf{0.0047} $ & $ 0.7872 \pm 0.0064 $ & $ 0.8054 \pm 0.0060 $ & $ \textbf{0.7160} \pm \textbf{0.0050} $ & $ \textbf{5.1653} \pm \textbf{0.1190} $ \\

\bottomrule
\end{tabular}%
}
\end{table}

\begin{table}[t]
\centering
\caption{Performance of the MNRL batching strategies, \HiMAR{} negative-refinement variants, and hierarchy-aware evaluation configurations. Results are reported as mean $\pm$ standard deviation over five random seeds. HR denotes hierarchy-aware Recall, and MR denotes Mean Rank.}
\label{tab:himar-results}
\resizebox{\textwidth}{!}{%
\begin{tabular}{lcccccc}
\toprule
\textbf{Method/Model} &
\textbf{Class Frequency} &
\textbf{R@1} &
\textbf{R@5} &
\textbf{R@10} &
\textbf{MRR} &
\textbf{MR} \\
\midrule
Conventional MNRL (standard batches)
& 5
& $0.7025 \pm 0.0113$
& $0.8539 \pm 0.0075$
& $0.8987 \pm 0.0046$
& $0.7713 \pm 0.0084$
& $7.1826 \pm 0.3105$ \\
MNRL + no-duplicate sampler
& 5 & 0.7011 $\pm$ 0.0177 & 0.8545 $\pm$ 0.0076 & 0.8943 $\pm$ 0.0076 & 0.7727 $\pm$ 0.0104 & 7.7371 $\pm$ 0.4129 \\
Multi-label-safe MNRL (no refinement)
& 5
& $0.7531 \pm 0.0068$
& $0.8639 \pm 0.0073$
& $0.8991 \pm 0.0063$
& $0.8045 \pm 0.0061$
& $7.4860 \pm 0.5000$ \\

\midrule

+ Exact hard negatives, top-1
& 5
& $0.6828 \pm 0.0198$
& $0.8355 \pm 0.0173$
& $0.8807 \pm 0.0161$
& $0.7521 \pm 0.0174$
& $8.2061 \pm 1.1522$ \\

\shortstack[l]{+ Exact hard negatives, top-1\\+ hierarchy-aware evaluation}
& 5
& \shortstack{$\mathrm{HR@1}_{\rho=1}: 0.7215 \pm 0.0203$\\
              $\mathrm{HR@1}_{\rho=2}: 0.7664 \pm 0.0230$}
& \shortstack{$\mathrm{HR@5}_{\rho=1}: 0.8770 \pm 0.0143$\\
              $\mathrm{HR@5}_{\rho=2}: 0.9168 \pm 0.0116$}
& \shortstack{$\mathrm{HR@10}_{\rho=1}: 0.9207 \pm 0.0111$\\
              $\mathrm{HR@10}_{\rho=2}: 0.9535 \pm 0.0084$}
& $0.7521 \pm 0.0174$
& $8.2061 \pm 1.1522$ \\

\midrule

\shortstack[l]{+ Hierarchy-aware hard negatives, top-1\\($d{\leq}2$ excluded)}
& 5
& $0.7198 \pm 0.0077$
& $0.8601 \pm 0.0052$
& $0.9024 \pm 0.0063$
& $0.7834 \pm 0.0053$
& $7.0303 \pm 0.4025$ \\

\shortstack[l]{+ Hierarchy-aware hard negatives, top-1\\+ hierarchy-aware evaluation}
& 5
& \shortstack{$\mathrm{HR@1}_{\rho=1}: 0.7619 \pm 0.0080$\\
              $\mathrm{HR@1}_{\rho=2}: 0.8116 \pm 0.0063$}
& \shortstack{$\mathrm{HR@5}_{\rho=1}: 0.8990 \pm 0.0090$\\
              $\mathrm{HR@5}_{\rho=2}: 0.9333 \pm 0.0083$}
& \shortstack{$\mathrm{HR@10}_{\rho=1}: 0.9353 \pm 0.0081$\\
              $\mathrm{HR@10}_{\rho=2}: 0.9610 \pm 0.0067$}
& $0.7834 \pm 0.0053$
& $7.0303 \pm 0.4025$ \\

\midrule

+ Exact hard negatives, top-3
& 5
& $0.7196 \pm 0.0108$
& $0.8504 \pm 0.0062$
& $0.8952 \pm 0.0058$
& $0.7796 \pm 0.0084$
& $7.3405 \pm 0.4630$ \\

\shortstack[l]{+ Exact hard negatives, top-3\\+ hierarchy-aware evaluation}
& 5
& \shortstack{$\mathrm{HR@1}_{\rho=1}: 0.7593 \pm 0.0092$\\
              $\mathrm{HR@1}_{\rho=2}: 0.8030 \pm 0.0089$}
& \shortstack{$\mathrm{HR@5}_{\rho=1}: 0.8928 \pm 0.0035$\\
              $\mathrm{HR@5}_{\rho=2}: 0.9278 \pm 0.0045$}
& \shortstack{$\mathrm{HR@10}_{\rho=1}: 0.9329 \pm 0.0044$\\
              $\mathrm{HR@10}_{\rho=2}: 0.9616 \pm 0.0038$}
& $0.7796 \pm 0.0084$
& $7.3405 \pm 0.4630$ \\

\midrule

+ Exact hard negatives, top-5
& 5
& $0.7495 \pm 0.0073$
& $0.8707 \pm 0.0049$
& $0.9101 \pm 0.0050$
& $0.8046 \pm 0.0066$
& $6.4780 \pm 0.3253$ \\

\shortstack[l]{+ Exact hard negatives, top-5\\+ hierarchy-aware evaluation}
& 5
& \shortstack{$\mathrm{HR@1}_{\rho=1}: 0.7876 \pm 0.0063$\\
              $\mathrm{HR@1}_{\rho=2}: 0.8267 \pm 0.0050$}
& \shortstack{$\mathrm{HR@5}_{\rho=1}: 0.9080 \pm 0.0028$\\
              $\mathrm{HR@5}_{\rho=2}: 0.9390 \pm 0.0040$}
& \shortstack{$\mathrm{HR@10}_{\rho=1}: 0.9428 \pm 0.0038$\\
              $\mathrm{HR@10}_{\rho=2}: 0.9685 \pm 0.0038$}
& $0.8046 \pm 0.0066$
& $6.4780 \pm 0.3253$ \\

\midrule

+ Semi-hard negatives, ranks 5--30
& 5
& $\textbf{0.7720} \pm \textbf{0.0102}$
& $\textbf{0.8958} \pm \textbf{0.0064}$
& $\textbf{0.9292} \pm \textbf{0.0047}$
& $\textbf{0.8277} \pm \textbf{0.0077}$
& $\textbf{5.2572} \pm \textbf{0.2155}$ \\

\shortstack[l]{+ Semi-hard negatives, ranks 5--30\\+ hierarchy-aware evaluation}
& 5
& \shortstack{$\mathrm{HR@1}_{\rho=1}: \textbf{0.8198} \pm \textbf{0.0080}$\\
              $\mathrm{HR@1}_{\rho=2}: \textbf{0.8583} \pm \textbf{0.0076}$}
& \shortstack{$\mathrm{HR@5}_{\rho=1}: \textbf{0.9265} \pm \textbf{0.0061}$\\
              $\mathrm{HR@5}_{\rho=2}: \textbf{0.9496} \pm \textbf{0.0037}$}
& \shortstack{$\mathrm{HR@10}_{\rho=1}: \textbf{0.9545} \pm \textbf{0.0030}$\\
              $\mathrm{HR@10}_{\rho=2}: \textbf{0.9711} \pm \textbf{0.0032}$}
& $\textbf{0.8277} \pm \textbf{0.0077}$
& $\textbf{5.2572} \pm \textbf{0.2155}$ \\

\midrule
\midrule
Conventional MNRL (standard batches)
& 50
& $0.7852 \pm 0.0047$
& $0.9326 \pm 0.0017$
& $0.9629 \pm 0.0014$
& $0.8508 \pm 0.0030$
& $2.3934 \pm 0.0552$
\\
MNRL + no-duplicate sampler & 50 & 0.8060 $\pm$ 0.0107 & 0.9314 $\pm$ 0.0026 & 0.9603 $\pm$ 0.0023 & 0.8626 $\pm$ 0.0064 & 2.4508 $\pm$ 0.0627 \\
Multi-label-safe MNRL (no refinement)
& 50
& $0.8199 \pm 0.0046$
& $0.9331 \pm 0.0042$
& $0.9605 \pm 0.0040$
& $0.8704 \pm 0.0041$
& $2.4625 \pm 0.1336$ \\

\midrule

+ Exact hard negatives, top-1
& 50
& $0.7800 \pm 0.0117$
& $0.9183 \pm 0.0042$
& $0.9537 \pm 0.0032$
& $0.8408 \pm 0.0086$
& $2.6432 \pm 0.0890$ \\

\shortstack[l]{+ Exact hard negatives, top-1\\+ hierarchy-aware evaluation}
& 50
& \shortstack{$\mathrm{HR@1}_{\rho=1}: 0.8138 \pm 0.0141$\\
              $\mathrm{HR@1}_{\rho=2}: 0.8493 \pm 0.0146$}
& \shortstack{$\mathrm{HR@5}_{\rho=1}: 0.9418 \pm 0.0038$\\
              $\mathrm{HR@5}_{\rho=2}: 0.9581 \pm 0.0039$}
& \shortstack{$\mathrm{HR@10}_{\rho=1}: 0.9701 \pm 0.0029$\\
              $\mathrm{HR@10}_{\rho=2}: 0.9796 \pm 0.0031$}
& $0.8408 \pm 0.0086$
& $2.6432 \pm 0.0890$ \\

\midrule

\shortstack[l]{+ Hierarchy-aware hard negatives, top-1\\($d{\leq}2$ excluded)}
& 50
& $0.8090 \pm 0.0054$
& $0.9310 \pm 0.0015$
& $0.9619 \pm 0.0011$
& $0.8629 \pm 0.0029$
& $2.4078 \pm 0.0361$ \\

\shortstack[l]{+ Hierarchy-aware hard negatives, top-1\\+ hierarchy-aware evaluation}
& 50
& \shortstack{$\mathrm{HR@1}_{\rho=1}: 0.8511 \pm 0.0072$\\
              $\mathrm{HR@1}_{\rho=2}: 0.8843 \pm 0.0067$}
& \shortstack{$\mathrm{HR@5}_{\rho=1}: 0.9533 \pm 0.0032$\\
              $\mathrm{HR@5}_{\rho=2}: 0.9662 \pm 0.0035$}
& \shortstack{$\mathrm{HR@10}_{\rho=1}: 0.9755 \pm 0.0015$\\
              $\mathrm{HR@10}_{\rho=2}: 0.9831 \pm 0.0012$}
& $0.8629 \pm 0.0030$
& $2.4078 \pm 0.0362$ \\

\midrule

+ Exact hard negatives, top-3
& 50
& $0.8101 \pm 0.0046$
& $0.9250 \pm 0.0027$
& $0.9564 \pm 0.0025$
& $0.8612 \pm 0.0034$
& $2.5361 \pm 0.0956$ \\

\shortstack[l]{+ Exact hard negatives, top-3\\+ hierarchy-aware evaluation}
& 50
& \shortstack{$\mathrm{HR@1}_{\rho=1}: 0.8429 \pm 0.0057$\\
              $\mathrm{HR@1}_{\rho=2}: 0.8742 \pm 0.0044$}
& \shortstack{$\mathrm{HR@5}_{\rho=1}: 0.9467 \pm 0.0024$\\
              $\mathrm{HR@5}_{\rho=2}: 0.9626 \pm 0.0026$}
& \shortstack{$\mathrm{HR@10}_{\rho=1}: 0.9724 \pm 0.0025$\\
              $\mathrm{HR@10}_{\rho=2}: 0.9823 \pm 0.0016$}
& $0.8612 \pm 0.0034$
& $2.5361 \pm 0.0956$ \\

\midrule

+ Exact hard negatives, top-5
& 50
& $0.8245 \pm 0.0047$
& $0.9327 \pm 0.0018$
& $0.9614 \pm 0.0016$
& $0.8729 \pm 0.0027$
& $2.3738 \pm 0.0639$ \\

\shortstack[l]{+ Exact hard negatives, top-5\\+ hierarchy-aware evaluation}
& 50
& \shortstack{$\mathrm{HR@1}_{\rho=1}: 0.8582 \pm 0.0044$\\
              $\mathrm{HR@1}_{\rho=2}: 0.8877 \pm 0.0028$}
& \shortstack{$\mathrm{HR@5}_{\rho=1}: 0.9533 \pm 0.0020$\\
              $\mathrm{HR@5}_{\rho=2}: 0.9677 \pm 0.0017$}
& \shortstack{$\mathrm{HR@10}_{\rho=1}: 0.9757 \pm 0.0015$\\
              $\mathrm{HR@10}_{\rho=2}: 0.9848 \pm 0.0013$}
& $0.8729 \pm 0.0027$
& $2.3738 \pm 0.0639$ \\

\midrule

+ Semi-hard negatives, ranks 5--30
& 50
& $\textbf{0.8288} \pm \textbf{0.0035}$
& $\textbf{0.9434} \pm \textbf{0.0015}$
& $\textbf{0.9695} \pm \textbf{0.0018}$
& $\textbf{0.8795} \pm \textbf{0.0025}$
& $\textbf{2.1524} \pm \textbf{0.0540}$ \\

\shortstack[l]{+ Semi-hard negatives, ranks 5--30\\+ hierarchy-aware evaluation}
& 50
& \shortstack{$\mathrm{HR@1}_{\rho=1}: \textbf{0.8680} \pm \textbf{0.0027}$\\
              $\mathrm{HR@1}_{\rho=2}: \textbf{0.8988} \pm \textbf{0.0019}$}
& \shortstack{$\mathrm{HR@5}_{\rho=1}: \textbf{0.9601} \pm \textbf{0.0013}$\\
              $\mathrm{HR@5}_{\rho=2}: \textbf{0.9724} \pm \textbf{0.0011}$}
& \shortstack{$\mathrm{HR@10}_{\rho=1}: \textbf{0.9799} \pm \textbf{0.0012}$\\
              $\mathrm{HR@10}_{\rho=2}: \textbf{0.9862} \pm \textbf{0.0007}$}
& $\textbf{0.8795} \pm \textbf{0.0025}$
& $\textbf{2.1524} \pm \textbf{0.0540}$ \\

\bottomrule
\end{tabular}%
}
\end{table}

\subsection{Evaluation Metrics}
\label{sec:evaluation-metrics}
\textbf{Exact Recall@$k$.}
Let $\mathcal{Q}_{\mathrm{eval}}$ denote the set of CVEs included
in the closed-world evaluation and let
$\mathcal{C}_{\mathrm{train}}$ denote the CWE candidate inventory
constructed from the corresponding training partition. For each CVE
$x_i$, we define the evaluable ground-truth label set as
\begin{equation}
\widetilde{\mathcal{Y}}_i
=
\mathcal{Y}_i \cap \mathcal{C}_{\mathrm{train}},
\end{equation}
where $\mathcal{Y}_i$ is the complete set of CWE labels annotated
for $x_i$. CVEs for which
$\widetilde{\mathcal{Y}}_i=\emptyset$ are excluded from the
closed-world evaluation and counted separately.

Let $\operatorname{TopK}(x_i)$ denote the set of the first $k$ CWE
candidates returned for $x_i$. Exact Recall@$k$ is defined as
\begin{equation}
\mathrm{R}@k
=
\frac{1}{|\mathcal{Q}_{\mathrm{eval}}|}
\sum_{x_i\in\mathcal{Q}_{\mathrm{eval}}}
\mathbb{I}
\left[
\operatorname{TopK}(x_i)
\cap
\widetilde{\mathcal{Y}}_i
\neq \emptyset
\right],
\label{eq:exact-recall}
\end{equation}
where $\mathbb{I}[\cdot]$ is the indicator function. A query is therefore counted as correct if at least one valid CWE label appears among the top-$k$ retrieved candidates. Matching is based on exact CWE identifiers; parent, child, sibling, or otherwise related CWE predictions do not receive credit under this metric.

For multi-label CVEs, Eq.~\ref{eq:exact-recall} measures top-$k$ retrieval success rather than complete recovery of all annotated CWE labels. Consequently, each CVE contributes equally to the
reported score regardless of how many CWE labels it has. We report exact Recall@$k$ for $k\in\{1,5,10\}$.

\textbf{Hierarchy-Aware Recall.}
Following the hierarchy-aware evaluation procedure introduced in
Section~\ref{sec:hierarchy-aware-evaluation}, let
$\operatorname{dist}_{\mathcal{G}}(c_1,c_2)$ denote the shortest-path
distance between two CWEs in the undirected CWE graph
$\mathcal{G}$. For CVE $x_i$, we define the minimum distance between
a top-$k$ prediction and an evaluable ground-truth CWE as
\begin{equation}
\Delta_i^{(k)}
=
\min_{\substack{
\hat{c}\in\operatorname{TopK}(x_i)\\
c\in\widetilde{Y}_i
}}
\operatorname{dist}_G(\hat{c},c),
\end{equation}
where $\widetilde{\mathcal{Y}}_i$ contains the valid CWE labels
available in the train-built candidate inventory. Hierarchy-aware
Recall@$k$ at radius $\rho$ is then defined as

\begin{equation}
\mathrm{HR}@k(\rho)
=
\frac{1}{|\mathcal Q_{\mathrm{eval}}|}
\sum_{x_i\in\mathcal Q_{\mathrm{eval}}}
\mathbb{I}\!\left[\Delta_i^{(k)}\leq\rho\right].
\end{equation}

We set $\operatorname{dist}_G(c,c)=0$ and assign infinite
distance to CWE pairs for which no path exists. At $\rho=0$, $\mathrm{HR}@k^{(0)}$ is equivalent to exact
Recall@$k$. We report results for $\rho\in\{1,2\}$.

\textbf{Mean Reciprocal Rank.}
Let $\pi_i(c)$ denote the one-based rank assigned to CWE candidate
$c$ for CVE $x_i$. For a multi-label CVE, we use the rank of its
highest-ranked valid CWE, $r_i^{*}$,
where $\widetilde{\mathcal{Y}}_i$ is the set of valid CWE labels
available in the train-built candidate inventory. Mean Reciprocal
Rank (MRR) is then defined as
\begin{equation}
\mathrm{MRR}
=
\frac{1}{|\mathcal{Q}_{\mathrm{eval}}|}
\sum_{x_i\in\mathcal{Q}_{\mathrm{eval}}}
\frac{1}{r_i^{*}}.
\label{eq:mrr}
\end{equation}
Higher MRR values therefore indicate better top-ranked retrieval performance.

\textbf{Mean Rank.}
Mean Rank (MR) reports the average position of the highest-ranked
valid CWE across the evaluated CVEs:
\begin{equation}
\mathrm{MR}
=
\frac{1}{|\mathcal{Q}_{\mathrm{eval}}|}
\sum_{x_i\in\mathcal{Q}_{\mathrm{eval}}}
r_i^{*}.
\label{eq:mean-rank}
\end{equation}
Lower MR values indicate better retrieval performance, with the optimal value being one.

\section{Results and Analysis}
\label{sec:results}

We organize the results around four research questions. 
Table~\ref{tab:baseline-results} reports external baselines, including lexical retrieval, frozen dense retrieval, cross-encoder reranking, and LLM-based reranking. Table~\ref{tab:himar-results} compares three MNRL batching strategies, including conventional shuffled MNRL, ordinary no-duplicate MNRL, and full multi-label-safe MNRL, followed by \HiMAR{} variants with negative refinement and hierarchy-aware evaluations.
Table~\ref{tab:temporal-results} presents \HiMAR{} performance on unseen 2026 data.
All values are means over five random seeds, and higher Recall@$k$, hierarchy-aware recall, and MRR and lower MR indicate better performance.

\begin{rqbox}
\textbf{RQ1: How effectively does \HiMAR{} retrieve valid CWE labels compared with MNRL batching variants and external retrieval/reranking baselines?}
\end{rqbox}

\textbf{Comparison of batching strategies.}
The purpose of the multi-label-safe sampler is to correct the contrastive training signal under multi-label supervision, not to specialize the model only for CVEs that have multiple labels at evaluation time. Because MNRL updates a shared encoder, invalid in-batch negatives can affect the learned embedding space used for both single-label and multi-label CVEs. We therefore interpret aggregate Recall@$k$ as an analyst-facing measure of retrieval success and compare the batching strategies to distinguish the effect of standard duplicate avoidance from that of the proposed multi-label-aware constraint.

Table~\ref{tab:himar-results} isolates the effect of the proposed batch construction by comparing conventional MNRL, ordinary no-duplicate MNRL, and full multi-label-safe MNRL using the same encoder, training pairs, splits, and evaluation protocol. The no-duplicate variant prevents duplicate CVE anchors and duplicate selected positive CWE labels within a batch but does not enforce the cross-anchor valid-label constraint used by \HiMAR{}. This separates standard MNRL duplicate avoidance from the multi-label-specific constraint.

In the 324-class setting, ordinary no-duplicate MNRL performs similarly to conventional MNRL, with R@1 changing from 0.7025 to 0.7011 and MRR from 0.7713 to 0.7727. In contrast, full multi-label-safe MNRL improves R@1 to 0.7531 and MRR to 0.8045. Thus, the fine-grained improvement is not explained by ordinary duplicate avoidance alone; it is primarily associated with preventing cross-anchor valid CWE labels from becoming in-batch negatives. In the 92-class setting, no-duplicate MNRL improves R@1 from 0.7852 to 0.8060 and MRR from 0.8508 to 0.8626, while full multi-label-safe MNRL further improves them to 0.8199 and 0.8704. These results indicate that standard duplicate avoidance contributes in the reduced label space, but the multi-label-aware constraint provides additional top-rank and reciprocal-rank gains.

\textbf{Fine-grained setting.}
The 324-class frequency-5 setting provides the more difficult evaluation: it
contains a larger candidate inventory and retains substantially more
low-support CWE classes. The frozen encoders perform poorly in this setting.
For example, \texttt{all-mpnet-base-v2} reaches only
$0.1137\pm0.0033$ R@1 and $0.4267\pm0.0065$ R@10, while
\texttt{all-MiniLM-L6-v2} reaches $0.1153\pm0.0029$ R@1 and
$0.3904\pm0.0042$ R@10. These results indicate that generic semantic
similarity alone does not reliably distinguish among fine-grained CWE
descriptions.

Among the external baselines, lexical class profiles are surprisingly
competitive. CVE2CWE-style TF-IDF obtains $0.6299\pm0.0243$ R@5 and
$0.7983\pm0.0055$ R@10, substantially outperforming BM25 and the frozen
dense encoders at deeper ranks. This advantage likely arises because each
TF-IDF candidate profile aggregates training CVE descriptions associated
with a CWE, exposing task-specific vulnerability terminology that is absent
from a generic CWE definition. Its R@1 remains limited to
$0.2621\pm0.0049$, however, showing that lexical overlap is less effective
for placing the correct CWE first.

The zero-shot cross-encoder does not provide a consistent improvement. When applied to BM25 candidates, it reduces R@1 from 0.1719 to 0.1319 and R@5 from 0.3881 to 0.3525.
Reranking frozen dense candidates improves R@5 from 0.2567 to 0.3631 but leaves R@1 nearly unchanged and remains well below the TF-IDF baseline.

GPT-5-mini is the strongest baseline at the first rank, increasing the
frozen dense retriever from $0.1137\pm0.0033$ to
$0.4972\pm0.0036$ R@1. Its R@10 reaches $0.5735\pm0.0058$, close to the
dense retriever's CandidateRecall@20 of $0.5779\pm0.0050$. This small gap
shows that the LLM generally ranks an available valid CWE effectively, but
its performance is bounded by the quality of the initial top-20 candidate
set. Because this pipeline reranks only 20 candidates, its reported MRR@20
and truncated MR@20 are not directly comparable with the full-ranking MRR
and MR of the other methods.
\HiMAR{} produces the strongest results throughout the fine-grained setting.
Multi-label-safe MNRL without refinement already achieves
$0.7531\pm0.0068$ R@1, $0.8639\pm0.0073$ R@5, and
$0.8991\pm0.0063$ R@10. Semi-hard refinement further improves these values
to $0.7720\pm0.0102$, $0.8958\pm0.0064$, and
$0.9292\pm0.0047$, respectively, while reaching
$0.8277\pm0.0077$ MRR and reducing MR to $5.2572\pm0.2155$.
Relative to the strongest external baseline for each recall cutoff, this
single \HiMAR{} configuration improves R@1 by 27.48 percentage points over
GPT-5-mini, R@5 by 26.59 points over TF-IDF, and R@10 by 13.09 points over
TF-IDF.

\textbf{Higher-support setting.}
All method families improve in the 92-class frequency-50 setting, where the
candidate inventory is smaller and low-support labels are removed. The
multi-label-safe model without refinement reaches $0.8199\pm0.0046$ R@1,
$0.9331\pm0.0042$ R@5, and $0.9605\pm0.0040$ R@10. Semi-hard refinement
provides the strongest single overall configuration, with
$0.8288\pm0.0035$ R@1, $0.9434\pm0.0015$ R@5,
$0.9695\pm0.0018$ R@10, $0.8795\pm0.0025$ MRR, and
$2.1524\pm0.0540$ MR. 

The strongest external R@1 in this setting is GPT-5-mini at
$0.6604\pm0.0047$, whereas TF-IDF provides the strongest external R@5 and
R@10 at $0.8649\pm0.0034$ and $0.9326\pm0.0037$. The semi-hard \HiMAR{} model
therefore improves these respective recall values by 16.84, 7.85, and 3.69
percentage points. The smaller margin at R@10 reflects the strength of the
TF-IDF class profiles in the reduced label space, but \HiMAR{} remains markedly
better at placing a valid CWE at the first few ranks.

\noindent\textbf{Answer to RQ1.}
\HiMAR{} outperforms lexical, frozen dense, zero-shot reranking, and external LLM-based baselines in both class-frequency settings. The comparison among conventional MNRL, ordinary no-duplicate MNRL, and multi-label-safe MNRL shows that standard duplicate avoidance alone does not explain the gains of the multi-label-safe encoder. Enforcing the multi-label-aware cross-anchor constraint yields further improvements in top-rank retrieval and MRR.

\begin{rqbox}
\textbf{RQ2: How Do Negative Selection Strategies Affect \HiMAR{} Retrieval Performance in CVE-CWE Mapping?}
\end{rqbox}

\textbf{Nearest negatives are consistently harmful.}
Selecting the single highest-ranked non-exact CWE as a hard negative degrades
performance in both settings. In the 324-class setting, exact top-1 refinement
reduces R@1 from $0.7531$ to $0.6828$ and MRR from $0.8045$ to $0.7521$;
MR worsens from $7.4860$ to $8.2061$. The same pattern appears in the
92-class setting, where R@1 falls from $0.8199$ to $0.7800$ and MRR from
$0.8704$ to $0.8408$. The relatively large standard deviations of the top-1
variant, particularly $0.0198$ for R@1 in the 324-class setting, also indicate
greater sensitivity to the split and initialization.

Hierarchy-aware exclusion partially corrects this failure. Excluding candidates
within two CWE-graph edges before choosing the top-1 negative raises the
fine-grained R@1 from $0.6828$ to $0.7198$ and MRR from $0.7521$ to
$0.7834$. In the higher-support setting, the corresponding values recover from
$0.7800$ to $0.8090$ R@1 and from $0.8408$ to $0.8629$ MRR. Nevertheless,
this variant generally remains below the unrefined multi-label-safe model at
the first rank, indicating that graph filtering reduces, but does not eliminate,
the ambiguity of the nearest semantic negatives.

\textbf{The useful hardness level depends on label support.} In the 324-class setting, increasing exact hard negatives from one to five
gradually recovers performance, but exact top-5 remains slightly below the
unrefined model at R@1 ($0.7495$ versus $0.7531$). It improves deeper ranking,
reaching $0.8707$ R@5, $0.9101$ R@10, and an MR of $6.4780$. Semi-hard
negatives from ranks 5--30 provide the best results across every exact metric
in this setting. Compared with no refinement, semi-hard mining improves R@1
by 1.89 points, R@5 by 3.19 points, R@10 by 3.01 points, and MRR by 2.32
points, while reducing MR by 2.23 ranks.

In the 92-class setting, exact negative mining becomes more
effective as more negatives are included. Exact top-5 is the strongest exact-hard-negative variant reported in Table~\ref{tab:himar-results}, but semi-hard mining achieves the highest mean across all five exact metrics. Relative to exact top-5, semi-hard mining improves
R@1 by 0.43 percentage points, R@5 by 1.07 points, R@10 by 0.81 points, and MRR by 0.66 points, while reducing MR by 0.2214 ranks.

\noindent\textbf{Answer to RQ2.}
Negative-selection strategy materially affects refinement.
Nearest non-exact negatives degrade performance, hierarchy-aware exclusion partially mitigates this degradation, and semi-hard selection produces the strongest overall results in both settings.

\begin{rqbox}
\textbf{RQ3: What Does Hierarchy-Aware Evaluation Reveal?}
\end{rqbox}

\label{sec:rq3-results}

As expected from its definition, hierarchy-aware recall is no lower than exact recall. The informative result is the size of the increase at each graph radius.
For the fine-grained semi-hard model,
exact R@1 is $0.7720$, while HR@1 at distances one and two reaches $0.8198$
and $0.8583$. Relative to exact R@1, hierarchy-aware evaluation increases
the proportion of successful queries by 4.78 percentage points
at radius one and 8.63 points at radius two. The gaps narrow at deeper cutoffs but remain
meaningful: exact R@10 is $0.9292$, compared with $0.9545$ HR@10 at distance
one and $0.9711$ at distance two.

The same pattern appears in the higher-support setting. For semi-hard mining,
exact R@1 of $0.8288$ increases to $0.8680$ at distance one and $0.8988$ at
distance two. Exact R@10 of $0.9695$ increases to $0.9799$ and $0.9862$,
respectively. The distance-two HR@10 of $0.9862\pm0.0007$ is the highest
hierarchy-aware top-10 result in Table~\ref{tab:himar-results}.

Hierarchy-aware evaluation also clarifies the behavior of hard negatives. In
the 324-class exact top-1 configuration, R@1 is only $0.6828$, but HR@1 at
distance two is $0.7664$. The 8.36-point difference indicates that a
substantial portion of its apparent exact errors remain close to an annotated
CWE. This pattern is consistent with the possibility that some nearest non-exact candidates occupy the same local taxonomy neighborhood as a valid label.

\noindent\textbf{Answer to RQ3.}
Many non-exact predictions remain within one or two graph edges of a valid CWE. Predictions outside this radius are more
distant or disconnected in the selected \texttt{ChildOf} graph, but are not necessarily semantically unrelated.


\begin{table}[t]
\centering
\caption{Forward temporal performance of \HiMAR{} trained on 2025 CVEs and evaluated on 2026 CVEs without additional fine-tuning. Results are reported as mean $\pm$ standard deviation over five random seeds. HR denotes hierarchy-aware Recall, and MR denotes Mean Rank. MRR and MR remain based on exact CWE matching. Closed-world metrics are computed over 2026 CVEs with at least one valid CWE in the 2025 train-built candidate inventory. Coverage was 98.35\% for frequency 5 (21{,}703/22{,}067 CVEs; 364 skipped) and 88.87\% for frequency 50 (19{,}612/22{,}067 CVEs; 2{,}455 skipped).}
\label{tab:temporal-results}
\resizebox{\textwidth}{!}{%
\begin{tabular}{lcccccc}
\toprule
\textbf{Method/Model} &
\textbf{Class Frequency} &
\textbf{R/HR@1} &
\textbf{R/HR@5} &
\textbf{R/HR@10} &
\textbf{MRR} &
\textbf{MR} \\
\midrule

\HiMAR{} + semi-hard negatives (ranks 5--30)
& 5
& $0.6769 \pm 0.0073$
& $0.8509 \pm 0.0028$
& $0.9020 \pm 0.0010$
& $0.7552 \pm 0.0050$
& $6.6364 \pm 0.0753$ \\

\quad + hierarchy-aware evaluation ($\rho = 1$)
& 5
& $\text{HR@1}: 0.7529 \pm 0.0031$
& $\text{HR@5}: 0.9007 \pm 0.0014$
& $\text{HR@10}: 0.9385 \pm 0.0018$
& $0.7552 \pm 0.0050$
& $6.6364 \pm 0.0753$ \\

\quad + hierarchy-aware evaluation ($\rho = 2$)
& 5
& $\text{HR@1}: 0.8080 \pm 0.0015$
& $\text{HR@5}: 0.9305 \pm 0.0014$
& $\text{HR@10}: 0.9607 \pm 0.0009$
& $0.7552 \pm 0.0050$
& $6.6364 \pm 0.0753$ \\

\midrule

\HiMAR{} + semi-hard negatives (ranks 5--30)
& 50
& $0.7461 \pm 0.0022$
& $0.9149 \pm 0.0010$
& $0.9553 \pm 0.0007$
& $0.8204 \pm 0.0013$
& $2.6374 \pm 0.0209$ \\

\quad + hierarchy-aware evaluation ($\rho = 1$)
& 50
& $\text{HR@1}: 0.8097 \pm 0.0038$
& $\text{HR@5}: 0.9420 \pm 0.0009$
& $\text{HR@10}: 0.9713 \pm 0.0007$
& $0.8204 \pm 0.0013$
& $2.6374 \pm 0.0209$ \\

\quad + hierarchy-aware evaluation ($\rho = 2$)
& 50
& $\text{HR@1}: 0.8544 \pm 0.0038$
& $\text{HR@5}: 0.9607 \pm 0.0004$
& $\text{HR@10}: 0.9816 \pm 0.0008$
& $0.8204 \pm 0.0013$
& $2.6374 \pm 0.0209$ \\

\bottomrule
\end{tabular}%
}
\end{table}


\begin{rqbox}
\textbf{RQ4: How Well Does \HiMAR{} Generalize to 2026 CVEs Without Additional Fine-Tuning?}
\end{rqbox}


To evaluate forward temporal generalization, we select the
semi-hard configuration with negative ranks 5--30 using only
the 2025 experiments. The five seed-specific models are then
applied to 2026 CVEs without retraining, parameter updates, or
temporal-test-set tuning. Table~\ref{tab:temporal-results}
reports the results. Following the closed-world protocol, these
metrics are computed over 2026 CVEs having at least one valid
CWE in the corresponding train-built 2025 candidate inventory.

Temporal separation primarily affects exact top-rank placement.
In the frequency-5 setting, R@1 decreases from
$0.7720$ in the within-2025 evaluation to $0.6769$ on 2026
CVEs, a reduction of 9.51 percentage points. The reductions
become smaller at deeper cutoffs: R@5 decreases by 4.49 points
to $0.8509$, while R@10 decreases by 2.72 points to $0.9020$.
MRR decreases from $0.8277$ to $0.7552$, and MR increases
from $5.2572$ to $6.6364$. Thus, although temporal shift makes
placing the exact CWE first more difficult, a valid CWE remains
within the top ten for more than 90\% of the evaluated CVEs.

The higher-support setting is more stable. R@1 decreases from
$0.8288$ to $0.7461$, whereas R@5 and R@10 decrease by only
2.85 and 1.42 percentage points, respectively, reaching
$0.9149$ and $0.9553$. MRR decreases from $0.8795$ to $0.8204$, and MR increases
moderately from $2.1524$ to $2.6374$. The consistently small
standard deviations indicate that this temporal pattern is
stable across the five trained models.

Hierarchy-aware evaluation shows that many temporal errors
remain close to a valid CWE. At distance two, HR@1 reaches
$0.8080$ and $0.8544$ in the frequency-5 and frequency-50
settings, improving over exact R@1 by 13.11 and 10.83
percentage points. At the top-ten cutoff, HR@10 reaches
$0.9607$ and $0.9816$, respectively. Temporal shift therefore
affects exact discrimination among related CWEs more strongly
than retrieval of the correct local weakness family.

\noindent\textbf{Answer to RQ4.}
\HiMAR{} retains strong deeper-rank performance under forward
temporal shift, but exact first-rank retrieval degrades,
particularly in the fine-grained setting. The smaller losses at
R@5 and R@10 and the strong hierarchy-aware results indicate
that many temporal errors concern the selection of a nearby CWE
rather than retrieval of a CWE that is more distant in the selected \texttt{ChildOf} graph.

\section{Discussion}
\label{sec:discussion}

\textbf{Multi-Label and Hierarchical Ambiguity.}
The two forms of ambiguity addressed by \HiMAR{} are related but distinct. Multi-label-safe batching protects CWEs explicitly annotated as valid for a CVE, thereby preventing demonstrable false negatives. Hierarchy-aware negative exclusion and evaluation address broader semantic ambiguity among nearby CWE nodes, including relationships not represented as multiple labels for a particular CVE. This does not imply that neighboring CWEs are equivalent; rather, it recognizes that annotation granularity and taxonomy structure affect both training and evaluation.

These mechanisms should not be collapsed into a single notion of correctness. Exact recall remains necessary because CWE-79 and a neighboring injection weakness can imply different remediation actions. However, treating a parent prediction and a distant, unrelated prediction as identical errors obscures useful information. Reporting exact and hierarchy-aware recall together therefore provides a more complete account of model behavior.

\textbf{Why the Closest Hard Negatives Hurt.}
The failure of exact top-1 mining is consistent across both frequency regimes and cannot be explained solely by rare labels. Semantic retrieval deliberately places related CWE descriptions close together; consequently, the highest-scoring non-exact candidate is where incomplete annotation and taxonomy-level ambiguity are most likely. Triplet refinement may then strongly separate concepts that share a mechanism or differ mainly in specificity.

Hierarchy-aware exclusion improves over exact top-1 mining but does not fully restore the unrefined R@1. Graph distance captures explicit parent-child structure, whereas ambiguity can also arise through other relations or similar descriptions. Semi-hard windows provide a complementary solution by avoiding the most suspicious portion of the ranking without requiring every ambiguous relationship to be enumerated.

\textbf{Efficiency and Baseline Behavior.}
\HiMAR{} retains the deployment advantage of a bi-encoder: canonical CWE embeddings can be precomputed, so each incoming CVE requires one query encoding followed by vector similarity search. Cross-encoders require a separate forward pass for every CVE-candidate pair, yet their mixed RQ1 results show that this additional computation does not necessarily improve fine-grained CWE discrimination without task-specific adaptation.

LLM reranking is further constrained by CandidateRecall@20, incurs per-query API cost and latency, and requires post-processing to produce a valid ordering. Its utility therefore depends on first-stage candidate coverage and the available inference budget, whereas \HiMAR{} directly ranks the full candidate inventory.

\textbf{Practical Implications.}
The results support an analyst-in-the-loop deployment that returns a short ranked list rather than a single opaque label. In the fine-grained setting, the semi-hard model retrieves an exact valid CWE within the top five for 89.58\% of evaluated CVEs and within the top ten for 92.92\%, allowing analysts to inspect several candidates without reviewing the entire CWE inventory.

An interface could further display taxonomy paths and relationships among retrieved candidates or compare suggestions with an existing annotation. Such explanations should support, not override, the ranked recommendations because a taxonomy-near result may still imply a different remediation decision.

\textbf{Implications for Researchers.}
The findings extend beyond CVE-to-CWE mapping. First, in-batch negative losses should be audited whenever an anchor can have multiple valid labels. Deduplicating selected positives is insufficient; each candidate must be checked against every anchor's complete valid-label set. Second, hard-negative mining in hierarchical label spaces should not assume that the nearest non-exact item is a trustworthy negative; semi-hard sampling or structure-aware exclusion provides a safer starting point. Third, evaluation should report candidate coverage and exact retrieval together with a clearly defined hierarchy-aware diagnostic, distinguishing failures of candidate generation, exact ranking, and taxonomy-level ambiguity.

\section{Threats to Validity}
\label{sec:threats}

\textbf{Internal Validity.}
We prevent direct information leakage by removing CVE and CWE identifiers and URLs, constructing candidate representations only from the training partition, and grouping identical cleaned CVE descriptions within the same split. However, near-duplicate vulnerability reports with different wording may still occur across partitions. The multi-label-safe sampler prevents annotated valid labels from being used as in-batch negatives, but it cannot protect valid associations missing from the source annotations. We report results over five seeds to reduce sensitivity to random splitting and initialization, although minor nondeterminism may remain.

\textbf{Construct Validity.}
CWE annotations may be incomplete, overly general, or inconsistent; therefore, some predictions counted as incorrect may still be plausible. Exact Recall@$k$ considers a multi-label CVE successful when at least one valid CWE is retrieved and thus does not measure recovery of all applicable labels. Hierarchy-aware recall provides additional context for taxonomy-near predictions, but shortest-path distance in an undirected, unweighted CWE graph is only an approximation of semantic similarity. We therefore report hierarchy-aware results alongside, rather than instead of, exact results.



\textbf{External Validity.}
The experiments use English CVE descriptions, 2025 CVE records from the shared repository snapshot, and a specific CWE hierarchy version. Results may differ across other time periods, data sources, vulnerability domains, or taxonomy versions. The 2026 evaluation measures only adjacent-year forward generalization and does not establish long-term temporal robustness. Furthermore, evaluation is closed-world: only CWEs observed during training are considered candidates, and CVEs without a train-observed valid label are excluded and counted separately. Consequently, the results do not establish performance on newly introduced or previously unseen CWE categories.



\section{Conclusion}
\label{sec:conclusion}

This paper presented \HiMAR{}, a Siamese retrieval framework that maps CVEs to canonical CWE descriptions while accounting for the multi-label and hierarchical nature of the task. \HiMAR{} uses multi-label-safe batching to prevent annotated valid CWEs from becoming in-batch negatives and applies an additional triplet-loss refinement stage with different negative-selection strategies.

Across the 324-class and 92-class settings, \HiMAR{} outperformed the evaluated baselines. Semi-hard negative selection provided the strongest overall balance, achieving Recall@10 of $0.9292$ and $0.9695$, respectively. The hierarchy-aware results further showed that many non-exact predictions remain close to a valid CWE in the taxonomy. When models trained on 2025 CVEs were evaluated without further fine-tuning on 2026 CVEs with at least one valid CWE in the training inventory, Recall@10 remained $0.9020$ and $0.9553$, respectively. Compared with the within-2025 evaluation, Recall@1 declined more than Recall@10 in both settings.

Overall, the findings support treating CVE-to-CWE mapping as multi-label hierarchical retrieval rather than flat classification. The current evaluation remains closed-world because valid labels must appear in the train-built candidate inventory. Future work should extend \HiMAR{} to previously unseen CWE categories and broader temporal settings.

\section*{Data Availability}
The dataset, source code, and research materials are publicly available as an open-access project on Zenodo (available at \url{https://zenodo.org/records/23004490}).  

\bibliographystyle{plain}
\bibliography{Refs}

@inproceedings{simonetto2024text2weak,
  title={Text2Weak: mapping {CVEs} to {CWEs} using description embeddings analysis},
  author={Simonetto, Stefano and van Ede, Thijs Sebastiaan and Bosch, Peter and Jonker, Willem and Oostveen, Ronan},
  booktitle={4th Workshop on Artificial Intelligence-Enabled Cybersecurity Analytics},
  year={2024}
}

@misc{nist_nvd_cve_process,
    author       = {{National Institute of Standards and Technology}},
  title        = {{CVE} Processing},
  year         = {2026},
  howpublished = {National Vulnerability Database (NVD), NIST},
  url          = {https://nvd.nist.gov/general/news/cve-process},
  note1         = {Accessed: 2026-02-11}
}

@misc{nist_nvd_cwe_slice,
  author       = {{National Institute of Standards and Technology}},
  title        = {{NVD} {CWE} Slice: Weakness Types and {CWE} Categories},
  year         = {2026},
  howpublished = {National Vulnerability Database},
  url          = {https://nvd.nist.gov/vuln/categories},
  note1         = {Accessed February 11, 2026}
}

@misc{cwe_list_4191,
  author       = {{MITRE}},
  title        = {{CWE} List Version 4.19.1},
  year         = {2026},
  howpublished = {Common Weakness Enumeration},
  url          = {https://cwe.mitre.org/data/index.html},
  note1         = {Accessed February 11, 2026}
}

@inproceedings{albanese2024cve2cwe,
  title     = {{CVE2CWE}: Automated Mapping of Software Vulnerabilities to Weaknesses Based on {CVE} Descriptions},
  author    = {Albanese, Massimiliano and Adebiyi, Olutola and Onovae, Frank},
  booktitle = {Proceedings of the 21st International Conference on Security and Cryptography (SECRYPT 2024)},
  pages     = {500--507},
  year      = {2024},
  doi       = {10.5220/0012770400003767},
  url       = {https://www.scitepress.org/Papers/2024/127704/127704.pdf}
}

@inproceedings{das2021v2wbert,
  author    = {Das, Siddhartha Shankar and Serra, Edoardo and
               Halappanavar, Mahantesh and Pothen, Alex and
               Al-Shaer, Ehab},
  title     = {{V2W-BERT}: A Framework for Effective Hierarchical
               Multiclass Classification of Software Vulnerabilities},
  booktitle = {2021 IEEE 8th International Conference on Data Science
               and Advanced Analytics (DSAA)},
  year      = {2021},
  pages     = {1--12},
  doi       = {10.1109/DSAA53316.2021.9564227}
}

@inproceedings{karpukhin2020dpr,
  title     = {Dense Passage Retrieval for Open-Domain Question Answering},
  author    = {Karpukhin, Vladimir and Oguz, Barlas and Min, Sewon and Lewis, Patrick and Wu, Ledell and Edunov, Sergey and Chen, Danqi and Yih, Wen-tau},
  booktitle = {Proceedings of EMNLP 2020},
  year      = {2020},
  url       = {https://aclanthology.org/2020.emnlp-main.550.pdf}
}

@article{brust2023romeo,
  title={ROMEO: A binary vulnerability detection dataset for exploring Juliet through the lens of assembly language},
  author={Brust, Clemens-Alexander and Sonnekalb, Tim and Gruner, Bernd},
  journal={Computers \& Security},
  volume={128},
  pages={103165},
  year={2023},
  publisher={Elsevier}
}

@article{mao2025towards,
  title={Towards explainable vulnerability detection with large language models},
  author={Mao, Qiheng and Li, Zhenhao and Hu, Xing and Liu, Kui and Xia, Xin and Sun, Jianling},
  journal={IEEE Transactions on Software Engineering},
  year={2025},
  publisher={IEEE}
}

@inproceedings{reimers2019sentencebert,
  author    = {Nils Reimers and Iryna Gurevych},
  title     = {Sentence-BERT: Sentence Embeddings using Siamese BERT-Networks},
  booktitle = {Proceedings of the 2019 Conference on Empirical Methods in
               Natural Language Processing and the 9th International Joint
               Conference on Natural Language Processing (EMNLP-IJCNLP)},
  pages     = {3982--3992},
  year      = {2019},
  doi       = {10.18653/v1/D19-1410}
}

@article{robertson2009probabilistic,
  author  = {Stephen Robertson and Hugo Zaragoza},
  title   = {The Probabilistic Relevance Framework: {BM25} and Beyond},
  journal = {Foundations and Trends in Information Retrieval},
  volume  = {3},
  number  = {4},
  pages   = {333--389},
  year    = {2009},
  doi     = {10.1561/1500000019}
}

@article{nogueira2019passage,
  title={Passage Re-ranking with {BERT}},
  author={Nogueira, Rodrigo and Cho, Kyunghyun},
  journal={arXiv preprint arXiv:1901.04085},
  year={2019}
}

@inproceedings{wang2020minilm,
  author    = {Wenhui Wang and Furu Wei and Li Dong and Hangbo Bao
               and Nan Yang and Ming Zhou},
  title     = {{MiniLM}: Deep Self-Attention Distillation for
               Task-Agnostic Compression of Pre-Trained Transformers},
  booktitle = {Advances in Neural Information Processing Systems},
  volume    = {33},
  pages     = {5776--5788},
  year      = {2020}
}

@misc{openaiTextEmbedding3Large,
  author       = {OpenAI},
  title        = {\texttt{text-embedding-3-large} Model},
  howpublished = {\url{https://developers.openai.com/api/docs/models/text-embedding-3-large}},
  note1         = {OpenAI API documentation; accessed August 18, 2026},
  year         = {2026}
}

@misc{openaiGPT5Mini,
  author       = {{OpenAI}},
  title        = {{GPT-5 mini} Model},
  howpublished = {\url{https://developers.openai.com/api/docs/models/gpt-5-mini}},
  note1         = {OpenAI API documentation; accessed August 18, 2026},
  year         = {2026}
}

@misc{mitreCWE,
  author       = {{The MITRE Corporation}},
  title        = {Common Weakness Enumeration},
  howpublished = {\url{https://cwe.mitre.org/data/downloads.html}},
  note1         = {Accessed August 19, 2026},
  year         = {2026}
}

@misc{nvdCVE202568616,
  author       = {{National Institute of Standards and Technology}},
  title        = {{CVE-2025-68616 Detail}},
  year         = {2026},
  howpublished = {\url{https://nvd.nist.gov/vuln/detail/CVE-2025-68616}},
  note1         = {National Vulnerability Database, accessed August 20, 2026}
}

@inproceedings{na2016study,
  title={A study on the classification of common vulnerabilities and exposures using na{\"\i}ve bayes},
  author={Na, Sarang and Kim, Taeeun and Kim, Hwankuk},
  booktitle={International Conference on Broadband and Wireless Computing, Communication and Applications},
  pages={657--662},
  year={2016},
  organization={Springer}
}

@inproceedings{aota2020automation,
  title={Automation of vulnerability classification from its description using machine learning},
  author={Aota, Masaki and Kanehara, Hideaki and Kubo, Masaki and Murata, Noboru and Sun, Bo and Takahashi, Takeshi},
  booktitle={2020 IEEE Symposium on Computers and Communications (ISCC)},
  pages={1--7},
  year={2020},
  organization={IEEE}
}

@article{singhal2001modern,
  title={Modern information retrieval: A brief overview},
  author={Singhal, Amit and others},
  journal={IEEE Data Eng. Bull.},
  volume={24},
  number={4},
  pages={35--43},
  year={2001}
}

@article{haddad2023automated,
  title={Automated mapping of {CVE} vulnerability records to {MITRE} {CWE} weaknesses},
  author={Haddad, Ashraf and Aaraj, Najwa and Nakov, Preslav and Mare, Septimiu Fabian},
  journal={arXiv preprint arXiv:2304.11130},
  year={2023}
}

@inproceedings{aghaei2019threatzoom,
  title={Threatzoom: neural network for automated vulnerability mitigation},
  author={Aghaei, Ehsan and Al-Shaer, Ehab},
  booktitle={Proceedings of the 6th Annual Symposium on Hot Topics in the Science of Security},
  pages={1--3},
  year={2019}
}

@article{kota2024cwe,
  title={{CWE} prediction using {CVE} description-the semantic similarity approach},
  author={Kota, Kethan and Manjunatha, A and others},
  journal={Procedia Computer Science},
  volume={235},
  pages={1167--1178},
  year={2024},
  publisher={Elsevier}
}

@inproceedings{simonetto2026knowing,
  title={Knowing your weaknesses is your greatest strength: Mapping {CVE} to {CWE} by leveraging {CWE} Hierarchy and {LLMs}},
  author={Simonetto, Stefano and Oostveen, Ronan and van Ede, Thijs and Bosch, Peter and Jonker, Willem},
  booktitle={21st ACM ASIA Conference on Computer and Communications Security, ACM ASIACCS 2026},
  year={2026},
  organization={ACM Press}
}

@inproceedings{nordqvist2026rag,
  title={RAG Against the Machine: Zero-Shot Software Vulnerabilities Classification using LLMs},
  author={Nordqvist, Edvin and Wang, Changjie and Ferlin, Simone and Scazzariello, Mariano and Chiesa, Marco},
  booktitle={Proceedings of the 3rd International Workshop on Large Language Models For Code},
  pages={184--191},
  year={2026}
}

@inproceedings{chuang2020debiased,
  author    = {Ching-Yao Chuang and Joshua Robinson and
               Yen-Chen Lin and Antonio Torralba and Stefanie Jegelka},
  title     = {Debiased Contrastive Learning},
  booktitle = {Advances in Neural Information Processing Systems},
  volume    = {33},
  pages     = {8765--8775},
  year      = {2020},
  url       = {https://proceedings.neurips.cc/paper/2020/hash/63c3ddcc7b23daa1e42dc41f9a44a873-Abstract.html}
}

@article{wang2024false,
  author    = {Shiqi Wang and Yeqin Zhang and Cam-Tu Nguyen},
  title     = {Mitigating the Impact of False Negative in Dense Retrieval
               with Contrastive Confidence Regularization},
  booktitle = {Proceedings of the AAAI Conference on Artificial Intelligence},
  journal = {Proceedings of the AAAI Conference on Artificial Intelligence},
  volume    = {38},
  number    = {17},
  pages     = {19171--19179},
  year      = {2024},
  doi       = {10.1609/aaai.v38i17.29885},
  url       = {https://ojs.aaai.org/index.php/AAAI/article/view/29885}
}

@inproceedings{zhan2021optimizing,
  author    = {Jingtao Zhan and Jiaxin Mao and Yiqun Liu and
               Jiafeng Guo and Min Zhang and Shaoping Ma},
  title     = {Optimizing Dense Retrieval Model Training with Hard Negatives},
  booktitle = {Proceedings of the 44th International ACM SIGIR Conference
               on Research and Development in Information Retrieval},
  pages     = {1503--1512},
  year      = {2021},
  doi       = {10.1145/3404835.3462880},
  url       = {https://doi.org/10.1145/3404835.3462880}
}

@article{zhang2024multilabel,
  author    = {Pingyue Zhang and Mengyue Wu},
  title     = {Multi-Label Supervised Contrastive Learning},
  booktitle = {Proceedings of the AAAI Conference on Artificial Intelligence},
  journal = {Proceedings of the AAAI Conference on Artificial Intelligence},
  volume    = {38},
  number    = {15},
  pages     = {16786--16793},
  year      = {2024},
  doi       = {10.1609/aaai.v38i15.29619},
  url       = {https://ojs.aaai.org/index.php/AAAI/article/view/29619}
}

@article{henderson2017efficient,
  title={Efficient natural language response suggestion for smart reply},
  author={Henderson, Matthew and Al-Rfou, Rami and Strope, Brian and Sung, Yun-Hsuan and Luk{\'a}cs, L{\'a}szl{\'o} and Guo, Ruiqi and Kumar, Sanjiv and Miklos, Balint and Kurzweil, Ray},
  journal={arXiv preprint arXiv:1705.00652},
  year={2017}
}

@inproceedings{song2020mpnet,
  author    = {Song, Kaitao and Tan, Xu and Qin, Tao and
               Lu, Jianfeng and Liu, Tie-Yan},
  title     = {{MPNet}: Masked and Permuted Pre-training for
               Language Understanding},
  booktitle = {Advances in Neural Information Processing Systems},
  volume    = {33},
  pages     = {16857--16867},
  year      = {2020}
}

@misc{allMpnetModel,
  author       = {{SentenceTransformers}},
  title        = {\texttt{all-mpnet-base-v2}},
  year         = {2026},
  howpublished = {\url{https://huggingface.co/sentence-transformers/all-mpnet-base-v2}},
  note1         = {Hugging Face model card; accessed August 28, 2026}
}

@misc{allMiniLMModel,
  author       = {SentenceTransformers},
  title        = {\texttt{all-MiniLM-L6-v2}},
  year         = {2026},
  howpublished = {\url{https://huggingface.co/sentence-transformers/all-MiniLM-L6-v2}},
  note1         = {Hugging Face model card; accessed August 28, 2026}
}

@misc{cveListV5,
  author       = {{CVE Program}},
  title        = {{CVE List V5}: Official {CVE} Records in {CVE} {JSON} 5 Format},
  year         = {2026},
  howpublished = {\url{https://github.com/CVEProject/cvelistV5}},
  note1         = {Accessed: <Month Day, Year>}
}

@inproceedings{schroff2015facenet,
  author    = {Florian Schroff and Dmitry Kalenichenko and James Philbin},
  title     = {{FaceNet}: A Unified Embedding for Face Recognition and Clustering},
  booktitle = {Proceedings of the IEEE Conference on Computer Vision and Pattern Recognition (CVPR)},
  pages     = {815--823},
  year      = {2015}
}

\end{document}